\documentclass[lettersize,journal]{IEEEtran}
\usepackage{amsmath,amsfonts,amssymb}
\usepackage{array}
\usepackage{booktabs}
\usepackage{multirow}
\usepackage{textcomp}
\usepackage{stfloats}
\usepackage{url}
\usepackage{graphicx}
\usepackage[export]{adjustbox}
\usepackage{cite}
\usepackage{algorithm}
\usepackage[noend]{algpseudocode}
\graphicspath{{figures/}}
\newcommand{\onlylong}[1]{}

\newcommand{\fig}[1]{\includegraphics[max width=\textwidth]{#1}}

\newcommand{\ott}{\tau^{\star}}          %
\newcommand{\tj}{\tau_{\mathrm{J}}}      %
\newcommand{\tjn}{\tau_{\mathrm{J}}^{\mathrm{net}}}  %
\newcommand{\pu}{\,p.u.}

\newtheorem{definition}{Definition}
\newtheorem{assumption}{Assumption}
\newtheorem{proposition}{Proposition}
\newtheorem{theorem}{Theorem}
\newtheorem{corollary}{Corollary}
\newtheorem{lemma}{Lemma}

\begin{document}

\newcommand{\proofsref}[1]{Appendix~\ref{#1}}
\title{Outage-Tolerance Time Under DER Communication Loss}
\author{Kaitai Yang, Meidi Sun,~\IEEEmembership{Member,~IEEE,} Xuan Wu,~\IEEEmembership{Member,~IEEE,} Yirui Zhao, Xian Liu, Mingyi Chen, and Qinglang Li\vspace{-11.96pt}%
\thanks{This work has been submitted to the IEEE for possible publication. Copyright may be transferred without notice, after which this version may no longer be accessible. This extended version adds the proofs and further results. This work was supported by the National Natural Science Foundation of China under Grant U25B2027. (Corresponding author: Meidi Sun.)}%
\thanks{K. Yang, X. Wu, X. Liu, M. Chen, and Q. Li are with Hunan University, Changsha 410006, China (e-mail: S2409W870@hnu.edu.cn; wuxuan@hnu.edu.cn).}%
\thanks{M. Sun is with Changsha University of Science \& Technology, Changsha 410114, China (e-mail: sunmeidi@csust.edu.cn).}%
\thanks{Y. Zhao is with Huazhong University of Science and Technology, Wuhan 430074, China (e-mail: yr\_zhao@hust.edu.cn).}}
\newcommand{\runhead}{EXTENDED VERSION}
\markboth{\runhead}{Yang \MakeLowercase{\textit{et al.}}: Outage-Tolerance Time Under DER Communication Loss}
\maketitle

\newcommand{\figcps}{%
\begin{figure*}[!t]
\centering
\fig{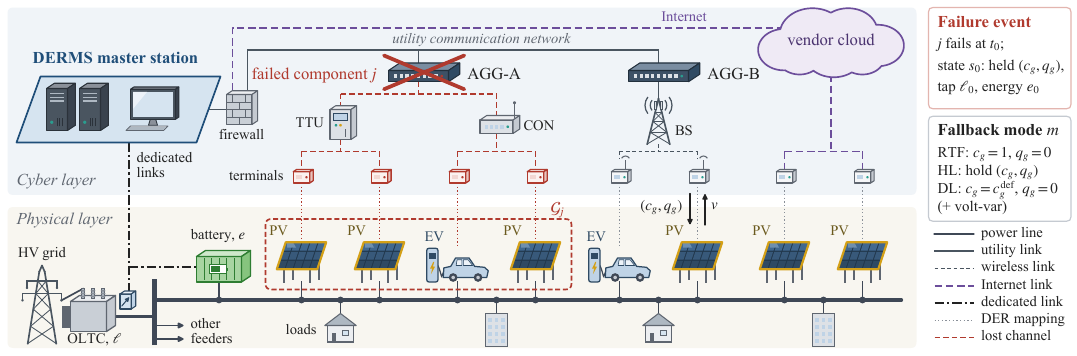}\caption{Cyber-physical model of an urban feeder. Cyber layer: DERMS master station, aggregation switches (AGG), field units (TTU, CON, BS), DER terminals, and a vendor cloud. A failure of AGG-A cuts the control paths of $\mathcal{G}_j$, which follow fallback mode $m$; the OLTC and battery keep dedicated links.}
\label{fig:cps}
\end{figure*}}

\newcommand{\figmechanism}{%
\begin{figure*}[!t]
\centering
\fig{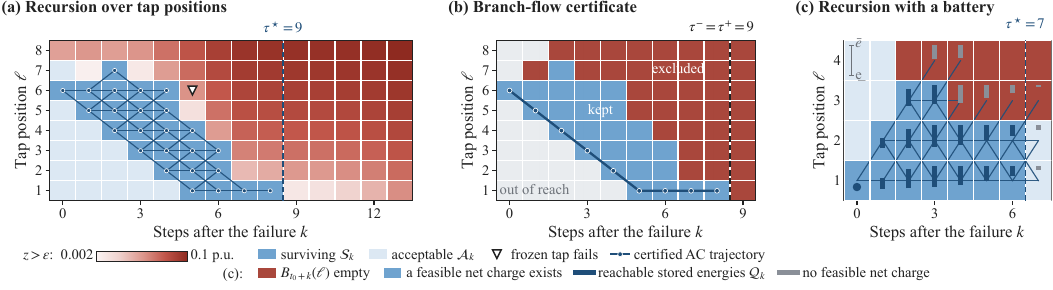}
\caption{Computation on two events. (a),~(b)~System~T, AGG-A of feeder~A fails at 08:00 (HL). (a)~Violation $z$ and surviving sets $\mathcal{S}_k$. (b)~Within tap reach, the LP excludes exactly the unacceptable nodes of~(a); with the certified trajectory, $\ott_{\mathrm{AC}}=9$. (c)~System~M with its battery, AGG-A fails at 09:00 (RTF).}
\label{fig:mechanism}
\end{figure*}}

\newcommand{\tabbound}{%
\begin{table*}[!t]
\caption{Computed OTT Against the Closed-Loop Judge\label{tab:bound}}
\centering
\footnotesize
\begin{tabular}{@{}llrcrcr@{}}
\toprule
Campaign & Mode & Events & Exceptions & \shortstack{Events with\\$1\le\ott<H$} & \shortstack{Attained (\%)\\{[95\% interval]}} & \shortstack{Recoverable ($\ott=H$),\\lost by the judge} \\
\midrule
\multirow{3}{*}{M, 2025 (181 days)} & RTF & 112\,944 & 0 & 2275 & 92.9 [89.9, 95.6] & 267 \\
 & HL & 112\,944 & 0 & 1823 & 93.3 [90.3, 95.8] & 285 \\
 & RTF + volt-var & 112\,944 & 0 & 919 & 78.0 [71.9, 83.3] & 771 \\
\multirow{2}{*}{T, rule-based taps (181 days)} & RTF & 143\,352 & 0 & 2064 & 31.2 [23.5, 39.6] & 3641 \\
 & HL & 143\,352 & 0 & 2101 & 30.1 [22.5, 38.1] & 3517 \\
\multirow{2}{*}{T, coordinated taps (61 days)} & RTF & 48\,312 & 0 & 781 & 84.4 [76.2, 91.4] & 115 \\
 & HL & 48\,312 & 0 & 770 & 84.0 [76.1, 91.3] & 138 \\
\multirow{2}{*}{I, stress scenario, 6-h window (27 days)} & RTF & 4158 & 0 & 201 & 100 & 0 \\
 & HL & 4158 & 0 & 234 & 100 & 0 \\
\bottomrule
\end{tabular}
\end{table*}}

\newcommand{\figbound}{%
\begin{figure*}[!t]
\centering
\fig{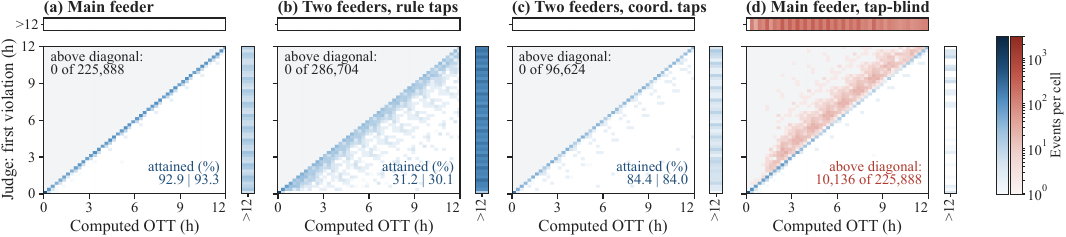}
\caption{Joint distribution of the computed OTT and the judge's first violation (RTF and HL; attainment as RTF\,$|$\,HL). (a),~(d):~System~M; (b),~(c):~System~T. Red in~(d): events that outlive the tap-blind criterion. Strips: events beyond 12~h (top: no violation, OTT below 12~h; right: violation, OTT of 12~h).}
\label{fig:bound}
\end{figure*}}

\newcommand{\figsystems}{%
\begin{figure*}[!t]
\centering
\fig{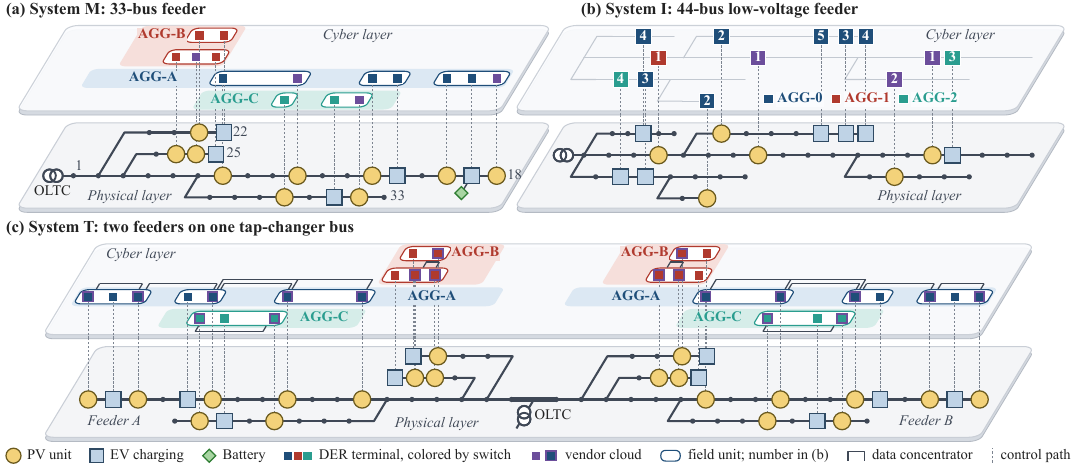}
\caption{Test systems. Lower plane: feeder with PV units, EV charging, and the battery of Section~\ref{sec:yardstick}. Upper plane: one terminal per DER, colored by its aggregation switch, with the DERs of each field unit; a dashed line joins a DER to its terminal.}
\label{fig:systems}
\end{figure*}}

\newcommand{\figranking}{%
\begin{figure*}[!t]
\centering
\fig{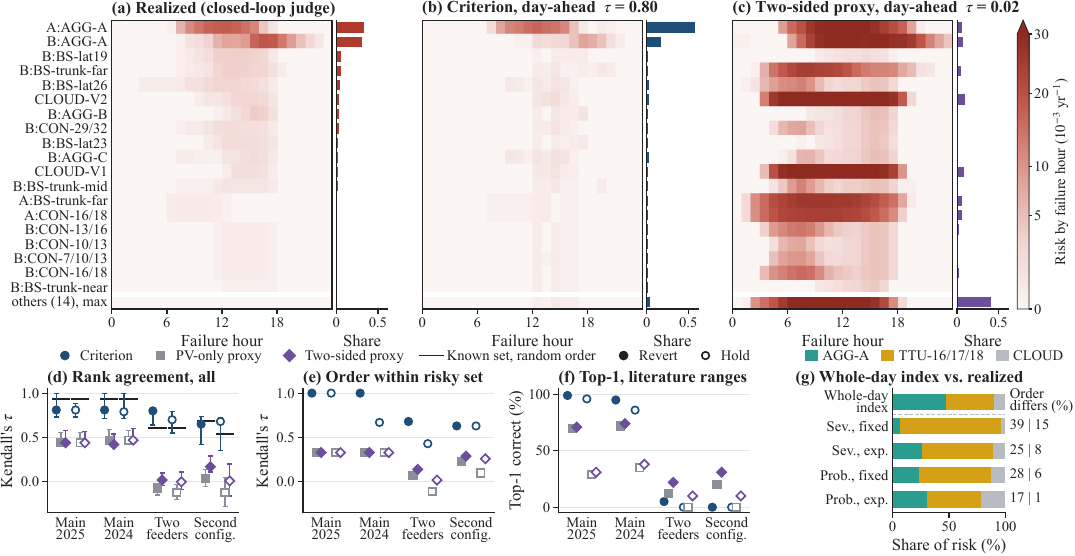}
\caption{Repair-aware risk. (a)--(c)~Risk by failure hour on System~T (RTF): realized, criterion, and two-sided proxy, both from the state at the failure instant; side bars give each component's share; ``others'': maximum (map) and sum (bar) of the 14 components without realized risk. (d)--(f)~Ranking quality on eight groups. (g)~Whole-day index~\cite{lu2023} against realized exposures under HL; right: share of draws with a different order (perturbed nominal\,$|$\,literature ranges).}
\label{fig:ranking}
\end{figure*}}

\newcommand{\figcontrol}{%
\begin{figure*}[!t]
\centering
\fig{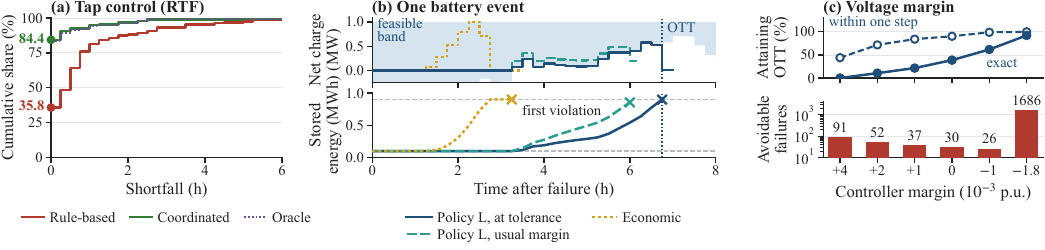}
\caption{The OTT as a yardstick. (a)~Cumulative distribution of the shortfall of three tap controls on System~T (RTF); dots: share with zero shortfall (attainment). (b)~One battery event: feasible net-charge band, net charge and stored energy under three policies. (c)~Controller margin of policy~L (RTF).}
\label{fig:control}
\end{figure*}}

\newcommand{\figstorage}{%
\begin{figure*}[!t]
\centering
\fig{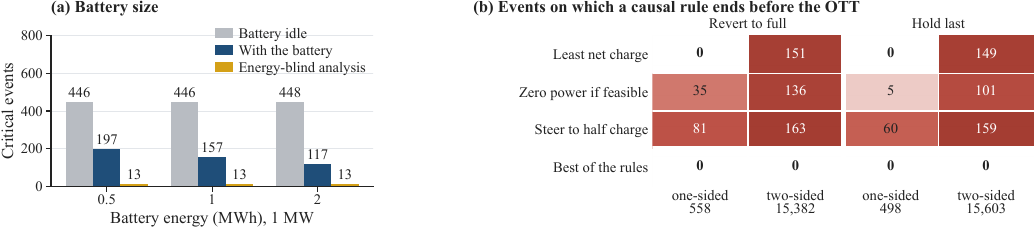}
\caption{Storage and causality. (a)~Critical events by battery capacity (31~days, RTF). (b)~Events with $\ott\ge1$ on which a causal battery rule ends before the OTT (interval model; best rule chosen in hindsight).}
\label{fig:storage}
\end{figure*}}

\begin{abstract}
Distributed energy resources (DERs) receive voltage-control commands from a management system. A communication failure interrupts command delivery to some DERs, which remain electrically connected. As generation and load change, the remaining controllable resources may fail to keep voltages within limits. Controller-specific simulations cannot show whether a violation comes from how resources are used or insufficient resources. The first calls for a better controller or forecasts, the second for timely repair. The outage-tolerance time (OTT) is proposed as the time from failure until a violation becomes unavoidable with the on-load tap changer, battery, and controllable DERs. A criterion computes the OTT by AC-verified successive linear programming and exact recursion over tap positions and stored energy. With one battery, a controller without forecasts provably avoids violations for the whole computed OTT when the upper voltage limit alone is at risk. When both limits are at risk, no such controller always does. In 1.7 million closed-loop simulations, none stays within limits beyond the computed OTT. Certified bounds prove it exact for all 331 sampled critical events without a battery and all 676 with a battery. Coordinated tap control avoids violations for the whole OTT in 84\% of cases, versus 35\% for rule-based~control.\end{abstract}

\begin{IEEEkeywords}
Communication failures, cyber-physical systems, distributed energy resources, distribution networks, energy storage, on-load tap changers, voltage control.
\end{IEEEkeywords}

\section{Introduction}
\label{sec:intro}

\IEEEPARstart{D}{riven} by falling costs and stricter emission standards, photovoltaic (PV) generation and electric vehicles (EVs) are spreading quickly. This growth brings new risks to the secure operation of urban distribution feeders, whose voltages are raised by reverse power flow from midday PV peaks and depressed by heavy evening load and EV charging~\cite{safavizadeh2019}. Voltages outside their limits degrade the supply to customers and trip PV inverters~\cite{ieee1547}. Oversizing the network for the worst case is not an adequate remedy for these voltage rises and drops~\cite{bolognani2019}. Therefore, active voltage regulation is required whenever high PV output, heavy load, or EV charging would drive the voltages outside their limits.

This regulation adjusts the tap position of the substation on-load tap changer (OLTC) and the net charge of battery storage~\cite{liu2012oltc}. PV inverters and EV chargers can also regulate the voltages through PV curtailment, reduced charging, and inverter reactive power~\cite{safavizadeh2019}. Distributed along the feeder, these devices are the distributed energy resources (DERs) considered in this paper. The OLTC and batteries are controlled directly over dedicated links, whereas the DERs are controlled remotely through a communication chain. A DER management system (DERMS) coordinates the DERs by sending active-power caps and reactive-power setpoints through this chain~\cite{zografopoulos2025}. These commands reach the DER terminals through aggregation switches and field units, or through vendor clouds over the Internet. Such coordination uses the DERs of the whole feeder and can steer the voltages within limits whenever these DERs suffice~\cite{bolognani2019}. However, coordinated voltage regulation depends on the availability of the communication chain~\cite{chen2025survey}.

The communication components of this chain can fail through ordinary hardware faults or availability attacks. At reported failure rates~\cite{liu2022csee}, a feeder with two dozen such components sees a failure every two to three years. Some of them, such as vendor clouds, are operated by third parties and are harder to protect and repair. For example, DER communication and control were disrupted by the 2019 sPower intrusion and, in 2022, by the Nordex breach and the satellite communication attack~\cite{chen2026}. Once a single component such as a switch or base station fails, all DERs behind it lose their remote control link at once and become uncontrollable, although they remain electrically connected. Instead of following the DERMS, the uncontrollable DERs switch to a preset fallback mode, such as reverting to full output, holding the last command, or applying a default limit~\cite{csip2018,liu2022csee,chen2026}. Part of the regulation capability is thus lost, and the remaining resources, namely the OLTC, the batteries, and the controllable DERs, must counteract the uncoordinated injections. The voltages stay within limits only while these resources suffice.

Daily changes in irradiance and load alter the injections that the remaining resources must counteract. For example, after a morning failure, PV inverters may hold a curtailment command set for low irradiance. As irradiance rises, this command no longer prevents a voltage rise. To compensate, the OLTC lowers its tap position by at most one position per step, and a battery absorbing the surplus eventually fills, so the voltages stay within limits for some time before exceeding the upper limit. In contrast, EV chargers reverting to full output after an evening-peak failure may push the voltages below the lower limit at once, whereas after a late-night failure under light load they may cause no violation. Hence, the time until a violation becomes unavoidable is determined by the failed communication component, the fallback mode, the failure instant, and the operating conditions. The operator needs this time to judge whether a repair, which takes 2 to 6~h~\cite{liu2022csee}, can finish before a violation becomes unavoidable.

Existing studies on communication failures in voltage regulation can be divided into three aspects: \textit{1)~Impact assessment:} The degradation of voltage regulation caused by these failures was quantified. Lu et al.~\cite{lu2023} found that agent-node failures have the greatest impact on consensus-based distributed regulation. Liu et al.~\cite{liu2022csee} sampled failures by sequential Monte Carlo simulation and found that the impact depends on the failure type and failed element. Both studies simulated specific controllers, and their results apply only to those controllers. \textit{2)~Mitigation measures:} Controllers and communication architectures were designed to maintain voltage regulation under degraded communication. Distributed voltage control was made robust against communication delays and packet dropouts in~\cite{wang2023}, and self-organizing communication architectures were used to mitigate denial-of-service attacks in~\cite{cameron2019}. Purely local controls were designed offline from optimal power flow in~\cite{karagiannopoulos2019} and were differentiated for the DERs that lose communication in~\cite{liu2022local}. Each study evaluated its own design, but did not compare it with the best that the remaining resources can achieve. \textit{3)~Tolerable-duration estimation:} Tolerable durations were estimated for link failures in a DERMS~\cite{comden2023} and for communication delays in PV voltage control~\cite{zhang2021delay}.  However, these durations are properties of the simulated controllers. For islanded microgrids, the survival time was used as a similar measure of how long critical load can be served after the main grid is lost~\cite{zhang2020survival}.{} In contrast, the main grid remains connected during a communication failure, and the risk is a voltage violation rather than a loss of supply. None of these studies determined the longest time for which the remaining resources can keep the voltages within limits after a communication failure.

To assess the time available for repair after a communication failure, operators need to know how long the remaining controllable resources can maintain voltages within limits for a given load and generation trajectory. Computing this maximum duration exactly poses three challenges. First, this duration ends only when no dispatch of the remaining resources keeps the voltages within limits, which cannot be shown by simulation. All dispatches are considered in the aggregate feasible region of DERs~\cite{wen2022} and the viability kernel~\cite{gillula2014}, but every resource is assumed controllable. After a failure, the uncontrollable DERs and their behavior depend on the failed component, the failure instant, and the fallback mode, so each combination is a separate problem. Second, the AC power flow makes the search for a dispatch within limits non-convex. A local solver may miss such a dispatch even when one exists, and a convex relaxation~\cite{low2014,coffrin2016} may admit one that the AC power flow does not. Thus, the former gives only a lower bound on this duration and the latter only an upper bound. Third, the tap position and the stored energy at each step depend on all earlier actions, so the steps cannot be computed one by one. An exact computation must treat the whole window as one mixed-integer non-convex program, whereas the security assessment of DER compromises in~\cite{shelar2017} analyzes a single steady state.

To address these issues, a novel outage-tolerance time (OTT) is proposed in this paper. The OTT is the time from the failure until no admissible dispatch keeps all voltages within limits under the AC power flow. A dispatch is admissible if it respects the limits of the remaining resources, including the tap rate limit and the energy limits of the batteries. The main contributions are summarized as follows:
\begin{enumerate}
\item The OTT is defined over all admissible dispatches and proved to be the longest time for which any controller can keep the voltages within limits.
\item A criterion is proposed to compute the OTT by AC-verified successive linear programming and an exact recursion over tap positions and stored energy. Lower and upper bounds on the exact OTT are certified by an interval-arithmetic enclosure, a branch-flow relaxation, and an order certificate at extreme dispatches. Where the two bounds meet, the computed OTT is exact.
\item A causal controller, which uses no forecasts, is proved to attain the computed OTT with one battery when only the upper voltage limit is at risk. It lowers the tap position as fast as allowed and charges the battery just enough at each step. When both limits are at risk or several batteries are present, it is proved that no causal controller always attains the OTT.
\end{enumerate}

Section~\ref{sec:model} presents the model, Sections~\ref{sec:criterion} and~\ref{sec:theory} develop the OTT and its causal attainment, Section~\ref{sec:cases} gives the case studies, and Section~\ref{sec:conclusion} concludes.

\section{System Model and Problem Statement}
\label{sec:model}

To formalize the OTT, this section presents the physical and cyber layers of the feeder, models the fallback modes of the uncontrollable DERs, and states the problem.

\figcps

\subsection{Physical Layer}
This paper considers a radial distribution feeder, as in standard test feeders such as the IEEE 33-bus feeder~\cite{baran1989}. Its voltages are regulated by the devices of Section~\ref{sec:intro}, namely an OLTC, PV inverters, EV chargers, and, where present, a battery. As in~\cite{bolognani2019}, the feeder is represented by a balanced AC model with constant-power loads. Let $\mathcal{N}=\{0,1,\dots,N\}$ denote the buses, with bus~0 at the secondary of the substation transformer, and let $t$ index the time steps of length~$\Delta$. Each DER $g\in\mathcal{G}=\mathcal{G}^{\mathrm{PV}}\cup\mathcal{G}^{\mathrm{EV}}$ is a PV unit with its inverter or a cluster of EV chargers. The exogenous inputs of step~$t$, collected in~$\xi_t$, are the active and reactive loads and, for each DER~$g$, the available PV power or the EV charging demand $a_{g,t}$. Each DER executes a command $(c_g,q_g)$, i.e., an active-power cap and a reactive-power setpoint. Its active power is
\begin{equation}
p_{g,t}=\min\bigl(c_g\bar{P}_g,\,a_{g,t}\bigr),\qquad c_g\in[0,1],
\label{eq:der}
\end{equation}
where $\bar{P}_g$ is the rating, and the cap $c_g$ curtails a PV unit or reduces the charging of an EV cluster. Unserved charging energy is not deferred, so EV charging does not couple the steps. A PV inverter also injects reactive power with $|q_g|\le\min(\bar{Q}_g,\kappa_g p_{g,t})$, where $\bar{Q}_g$ limits the reactive power and $\kappa_g$ limits its ratio to the active power. This capability shrinks at low output as in~\cite{ieee1547}, whereas an EV cluster has $q_g=0$.

This paper assumes that the OLTC and the battery use dedicated links, which DER communication failures do not affect. The OLTC sets the substation voltage with tap positions $\ell\in\mathcal{L}=\{1,\dots,|\mathcal{L}|\}$ and moves by at most $r$ positions per step. A battery, where present, has net charge $b\in[-\bar{P}_{\mathrm{b}},\bar{P}_{\mathrm{b}}]$, i.e., its charging power, which is negative when it discharges. Its stored energy evolves as
\begin{equation}
e_{t+1}=f(e_t,b_t)=e_t+\Delta\bigl(\eta\,b_t^{+}-b_t^{-}/\eta\bigr),
\label{eq:soc}
\end{equation}
where $\eta\in(0,1]$ is the efficiency, $b^{\pm}=\max(\pm b,0)$, and the stored energy stays within $\underline{e}\le e_t\le\bar{e}$.

As described in Section~\ref{sec:cyber}, when a communication component fails, the DERMS loses remote control of the DERs whose control paths include that component but retains control of all other DERs. A dispatch $x$ then comprises the net charge of the battery and the active and reactive injections of the controllable DERs, which respect~\eqref{eq:der} and the reactive capability. Given the injections $w$ of the uncontrollable DERs and a tap position~$\ell$, the AC power flow gives the monitored outputs $y=h_\ell(x,w,\xi_t)$. These outputs are the bus voltage magnitudes, and branch loadings can be monitored in the same way. With limits $\underline{y}\le y\le\bar{y}$, the violation is defined as the largest excursion in p.u.,
\begin{equation}
\nu(y)=\max\Bigl\{\max_i\,(y_i-\bar{y}_i),\;\max_i\,(\underline{y}_i-y_i),\;0\Bigr\}.
\label{eq:viol}
\end{equation}

A step is \emph{acceptable} if $\nu(y)\le\varepsilon$, where the small tolerance $\varepsilon$ absorbs numerical noise.

\subsection{Cyber Layer and Communication Failures}
\label{sec:cyber}
Like most distribution automation systems~\cite{liu2022local,cameron2019}, the cyber layer is organized in levels (Fig.~\ref{fig:cps}). The DERMS controls the DERs through communication components $j\in\mathcal{C}$, with aggregation switches (AGG) at the upper level and field units at the lower level, namely transformer terminal units (TTU), data concentrators (CON), and base stations (BS) for wireless access. DER terminals connect the DERs to this hierarchy, and vendor clouds bypass it over the Internet. The remote control link of a DER traverses a set of components, called its control path. As in~\cite{liu2022local}, a control path is out of service when any of its components fails. When $j$ fails at $t_0$, the DERs whose control path contains~$j$, collected in~$\mathcal{G}_j$, become uncontrollable, whereas all other DERs remain controllable. As in~\cite{lu2023}, only single failures and the loss of communication are modeled, not data-integrity attacks. 

\subsection{Fallback Modes}
An uncontrollable DER follows a preset fallback mode~$m$, commonly reverting to full output, holding the last command~\cite{liu2022csee,chen2026}, or applying a default limit~\cite{csip2018}. Under revert-to-full (RTF), the DER returns to $c_g=1$ and $q_g=0$. Under hold-last (HL), it keeps the last command $(c_g,q_g)$ received, clipped to its capability. HL can still lead to a violation, because the held command was issued for the inputs before the failure. When the PV availability or the load later changes, the active power in~\eqref{eq:der} can rise up to the held cap, while the held $q_g$ cannot respond. Under a default limit (DL), the DER replaces its command by a cap $c_g=c_g^{\mathrm{def}}$, set before the failure~\cite{liu2022local} as a fraction of the rating, with $q_g=0$.  Each mode can be combined with local volt-var control~\cite{ieee1547}, under which an uncontrollable PV inverter sets $q_g$ autonomously from its bus voltage.{} Without volt-var, the injections $w_t$ of the uncontrollable DERs are determined by $\xi_t$ and the fallback commands, so they are exogenous. With volt-var, the reactive injections depend on the bus voltages and are solved together with the power flow. The case studies use RTF, HL, and RTF with volt-var. Besides the inputs $\xi_t$, the evolution of the feeder after the failure depends only on the state at the failure instant,
\begin{equation}
s_0=\bigl(c_{\mathcal{G}_j}(t_0-1),\;q_{\mathcal{G}_j}(t_0-1),\;\ell_0,\;e_0\bigr),
\label{eq:state}
\end{equation}
where $c_{\mathcal{G}_j}(t_0-1)$ and $q_{\mathcal{G}_j}(t_0-1)$ are the last commands of the uncontrollable DERs before the failure, $\ell_0$ is the tap position in force at $t_0$, and $e_0$ is the stored energy.

\subsection{Problem Statement}
Each communication failure event is represented by a triple $(j,t_0,m)$, where $j$ is the failed communication component, $t_0$ is the time at which it fails, and $m$ is the fallback mode adopted by all DERs that lose remote control. The state $s_0$ of the event is that of the operation without a failure, called healthy operation, at~$t_0$. With $k=t-t_0$ counting the steps since the failure, a multi-step dispatch, or trajectory $(\ell_k,x_k)_{k\ge0}$, is \emph{admissible} if it meets three conditions. First, it starts from $\ell_0$ and satisfies $|\ell_k-\ell_{k-1}|\le r$ for $k\ge1$. Second, it dispatches only the controllable DERs $\mathcal{G}\setminus\mathcal{G}_j$ within their capabilities. Third, its stored energy follows~\eqref{eq:soc} from $e_0$ and stays within its limits. The question is how long after a failure within a window of $H$ steps, some admissible trajectory keeps every step acceptable. For a given state $s_0$, the answer must not depend on the controller used after the failure.

\newcommand{\algott}{%
\begin{algorithm}[!t]
\caption{Computation of the OTT of one event $(j,t_0,m)$}
\label{alg:ott}
\begin{algorithmic}[1]
\Require set $\mathcal{G}_j$ of uncontrollable DERs, fallback mode $m$ with the commands held at $t_0$, inputs of steps $t_0,\dots,{t_0+H-1}$, tap positions $\mathcal{L}$, rate $r$, initial position $\ell_0$ (battery: stored energy $e_0$)
\Ensure $\ott$ and AC-verified witness dispatches (with a battery, the reachable sets $\mathcal{Q}_k$ instead)
\For{$k=0$ to $H-1$}
\State $t\gets t_0+k$; apply fallback mode $m$ to the DERs in $\mathcal{G}_j$
\If{no battery}
\State $z_t(\ell)\gets\infty$ for all $\ell\in\mathcal{L}$
\For{$\ell\in\mathcal{L}$ with $z^{0}_t(\ell)\le3\varepsilon$}
\State run the SLP~\eqref{eq:lp} from the healthy dispatch, an AC power flow after each LP
\State $z_t(\ell)\gets$ AC violation~\eqref{eq:witness}
\EndFor
\State $\mathcal{A}_k\gets\{\ell:z_t(\ell)\le\varepsilon\}$;\ $\mathcal{S}_k$ by~\eqref{eq:recursion}
\If{$\mathcal{S}_k=\emptyset$} \Return $\ott\gets k$ \EndIf
\Else
\State compute each $B_t(\ell)$ at two extreme dispatches
\State $\mathcal{Q}_{k+1}$ by~\eqref{eq:bess-rec}
\If{$\mathcal{Q}_{k+1}=\emptyset$} \Return $\ott\gets k$ \EndIf
\EndIf
\EndFor
\State \Return $\ott\gets H$
\end{algorithmic}
\end{algorithm}}

\section{Outage-Tolerance Time}
\label{sec:criterion}

 To address the three challenges introduced in Section~\ref{sec:intro}, Section~\ref{sec:def} first defines the OTT and shows that it bounds how long any admissible controller can maintain voltages within limits after a communication failure. For each time step and tap position, Section~\ref{sec:zt} estimates the smallest violation using successive linear programming and checks the resulting dispatch against the AC power flow equations. Sections~\ref{sec:tap} and~\ref{sec:bess} then link successive time steps by tracking the reachable tap positions and, when a battery is present, the corresponding ranges of stored energy. Finally, Section~\ref{sec:outer} establishes certified lower and upper bounds on the exact OTT. When the bounds coincide, they determine the OTT exactly.
\figmechanism
\subsection{Definition and Bound Property}
\label{sec:def}
\begin{definition}
The outage-tolerance time of an event is
\begin{equation}
\begin{split}
\ott_{\mathrm{AC}}=\max\bigl\{\tau\le H:\ &\exists\ \text{admissible }(\ell_k,x_k)_{k<\tau}\\
&\text{with }\nu(y_k)\le\varepsilon,\ k<\tau\bigr\},
\end{split}
\label{eq:ott}
\end{equation}
where $\tau$ ranges over the integers $0,\dots,H$, and the AC power flow gives $y_k=h_{\ell_k}(x_k,w_{t_0+k},\xi_{t_0+k})$. The subscript AC marks the exact OTT under this power flow. If this OTT is shorter than the window~$H$, the event is \emph{critical}.
\end{definition}

In other words, the OTT counts the steps before a violation becomes unavoidable with the remaining resources. For any controller $\pi$ of these resources, let $\tau_\pi=\min\{k:\nu(y_k^\pi)>\varepsilon\}$ denote its first violation step ($H$ if none). The trajectory of $\pi$ on steps $0,\dots,\tau_\pi-1$ is admissible and acceptable, so it is one of the trajectories in~\eqref{eq:ott}. Every controller therefore satisfies
\begin{equation}
\tau_\pi\le\ott_{\mathrm{AC}}.
\label{eq:bound}
\end{equation}

The OTT thus separates two causes of a violation. A violation at the OTT is due to insufficient resources, because no admissible trajectory avoids it. A violation before the OTT is due to how the resources are used, because some admissible trajectory avoids it. Finding that trajectory may require forecasts (Section~\ref{sec:causal}). A controller with perfect forecasts reaches $\tau_\pi=\ott_{\mathrm{AC}}$ by following a trajectory that attains the maximum in~\eqref{eq:ott}. A controller is \emph{causal} if its decision at step $k$ uses only the inputs and states up to step~$k$. The shortfall $\ott_{\mathrm{AC}}-\tau_\pi$ counts the steps that a causal controller loses.

Because $\ott_{\mathrm{AC}}$ is hard to compute exactly (Section~\ref{sec:intro}), the following sections compute a lower bound $\ott\le\ott_{\mathrm{AC}}$, called the computed OTT, and an upper bound $\tau^{+}\ge\ott_{\mathrm{AC}}$, both certified in Section~\ref{sec:outer}. Since $\ott$ may be smaller than $\ott_{\mathrm{AC}}$, the bound~\eqref{eq:bound} does not imply $\tau_\pi\le\ott$. Section~\ref{sec:validity} therefore tests $\tau_\pi\le\ott$ in closed-loop simulations with a separately implemented controller.

\subsection{Per-Step Unavoidable Violation}
\label{sec:zt}
Without a battery, only the tap position couples successive steps. Each step $t$ at tap position $\ell$ (one cell of Fig.~\ref{fig:mechanism}(a)) can therefore be assessed separately, by the smallest violation that the controllable DERs can achieve,
\begin{equation}
z_t^{\mathrm{AC}}(\ell)=\min_{x\in\mathcal{X}_t}\ \nu\bigl(h_\ell(x,w_t,\xi_t)\bigr),
\label{eq:zt}
\end{equation}
where $\mathcal{X}_t$ collects their dispatches respecting~\eqref{eq:der} and the reactive capability. To approximate~\eqref{eq:zt}, the criterion applies successive linear programming (SLP). At iteration $n$, it linearizes the outputs around the AC operating point $y^{(n)}$ of the current dispatch $x^{(n)}$. It then solves the linear program (LP)
\begin{subequations}
\label{eq:lp}
\begin{align}
\min_{x\in\mathcal{X}_t,\,z\ge0}\ \ & \rho z+\sum_{g}\gamma_g\,(a_{g,t}-p_g)+\gamma_q\sum_{g}|q_g| \label{eq:lp-obj}\\
\text{s.t.}\ \ & y^{(n)}+K_\ell\,(x-x^{(n)})\le\bar{y}-\iota\mathbf{1}+z\mathbf{1}, \label{eq:lp-up}\\
& y^{(n)}+K_\ell\,(x-x^{(n)})\ge\underline{y}+\iota\mathbf{1}-z\mathbf{1}, \label{eq:lp-lo}
\end{align}
\end{subequations}
where $K_\ell$ is the sensitivity matrix of the outputs to the DER injections at a reference state of that step and tap position. With volt-var, $K_\ell$ also includes the local response of the uncontrollable PV inverters. The margin $\iota$ keeps the linearized outputs slightly inside the limits, and the weights $\gamma_g$ and $\gamma_q$ penalize curtailment, reduced charging, and reactive effort. The large weight $\rho$ gives priority to the violation $z$ of the linearized outputs over the dispatch cost. An AC power flow at the solution of~\eqref{eq:lp} then gives the next operating point $y^{(n+1)}$. At termination, the SLP returns the violation of the final dispatch $\hat{x}$ under the AC power flow,
\begin{equation}
z_t(\ell):=\nu\bigl(h_\ell(\hat{x},w_t,\xi_t)\bigr)\ \ge\ z_t^{\mathrm{AC}}(\ell).
\label{eq:witness}
\end{equation}

Hence, if $z_t(\ell)\le\varepsilon$, the final dispatch $\hat{x}$ keeps the step acceptable in the AC model and is called its \emph{witness dispatch}.

 To save computation, the violation $z_t^0(\ell)$ is first computed with all DERs controllable. A failure only removes control options and cannot reduce the smallest violation~\eqref{eq:zt}, so a tap position with $z_t^0(\ell)>3\varepsilon$ is skipped without solving~\eqref{eq:lp}. This screen is heuristic, because the computed $z_t^0(\ell)$ may exceed the exact value, but it can only lower the computed OTT.
\algott
\subsection{Reachability Recursion over Tap Positions}
\label{sec:tap}
The tap rate limit then links these per-step violations across steps. Let $\mathcal{A}_k=\{\ell\in\mathcal{L}:z_{t_0+k}(\ell)\le\varepsilon\}$ collect the tap positions at which step $k$ is acceptable. Among them, the surviving set $\mathcal{S}_k$ contains the tap positions that a rate-limited tap path can reach at step $k$ while keeping all steps up to $k$ acceptable. These surviving sets follow from the recursion
\begin{equation}
\begin{aligned}
\mathcal{S}_0&=\{\ell_0\}\cap\mathcal{A}_0,\\
\mathcal{S}_k&=\mathcal{A}_k\cap\bigl\{\ell:|\ell-\ell'|\le r,\ \ell'\in\mathcal{S}_{k-1}\bigr\},\quad k\ge1.
\end{aligned}
\label{eq:recursion}
\end{equation}

\begin{proposition}
\label{prop:tap}
Without a battery, for given per-step values $z_t(\ell)$, let step $t$ at tap position $\ell$ be acceptable if and only if $z_t(\ell)\le\varepsilon$. Then the longest acceptable trajectory lasts $\min\{k:\mathcal{S}_k=\emptyset\}$ steps, or $H$ if no $\mathcal{S}_k$ is empty.
\end{proposition}

Applied to the per-step values~\eqref{eq:witness}, Proposition~\ref{prop:tap} yields the computed OTT $\ott$ used hereafter (proof in~\proofsref{app:rec}). If the OLTC can already move in the failure step, the recursion instead starts from $\mathcal{S}_0=\mathcal{A}_0\cap\{\ell:|\ell-\ell_0|\le r\}$. Section~\ref{sec:yardstick} uses this variant for the coordinated tap controls.

For example, Fig.~\ref{fig:mechanism}(a) illustrates this recursion on one event from Section~\ref{sec:cases}. As morning over-voltage builds up, the surviving sets follow the acceptable tap positions downward within the tap rate limit. The resulting OTT is 9~steps (2.25~h), whereas a tap frozen at the failure instant fails after 5~steps.

\subsection{Interval of Feasible Net Charge for a Battery}
\label{sec:bess}
With a battery, the stored energy also couples successive steps. At step $t$ and tap position $\ell$, let $B_t^{\mathrm{AC}}(\ell)$ be the set of net charges $b$ for which some dispatch of the controllable DERs keeps the step acceptable. The criterion approximates this set by an interval $B_t(\ell)=[\beta_t(\ell),\bar{\beta}_t(\ell)]$ and computes its ends at two extreme dispatches. Smaller nodal injections, where charging counts as a negative injection, lower the highest voltage, as Section~\ref{sec:outer} certifies per step and tap position. For the lower end, every controllable EV cluster therefore charges at full demand. Every controllable PV unit operates at either end of its capability edge $q_g=-\kappa_gp_g$ (zero output or the largest reactive absorption), chosen jointly to minimize the highest voltage. A scalar root search with the AC power flow finds the net charge at which this voltage meets its limit $\bar{y}_i+\varepsilon$, and $\beta_t(\ell)$ lies $10^{-7}$~MW above this root. The upper end $\bar{\beta}_t(\ell)$ follows likewise from the largest injections and the lower limit. In addition, the energy limits restrict the net charge to $[\underline{b}(e),\bar{b}(e)]$, with $\underline{b}(e)=-\min\bigl(\bar{P}_{\mathrm{b}},\eta(e-\underline{e})/\Delta\bigr)$ and $\bar{b}(e)=\min\bigl(\bar{P}_{\mathrm{b}},(\bar{e}-e)/(\eta\Delta)\bigr)$. Together, both intervals and the tap rate limit give the sets of reachable states (tap position, stored energy) at the start of each step,
\begin{equation}
\begin{aligned}
\mathcal{Q}_0&=\{(\ell_0,e_0)\},\\
\mathcal{Q}_{k+1}&=\bigl\{(\ell',f(e,b)):(\ell,e)\in\mathcal{Q}_k,\ |\ell'-\ell|\le r,\\
&\qquad\qquad b\in B_{t_0+k}(\ell)\cap[\underline{b}(e),\bar{b}(e)]\bigr\}.
\end{aligned}
\label{eq:bess-rec}
\end{equation}

The model with these intervals is called the interval model. Its OTT, also denoted $\ott$, is the first step $k$ at which no state in $\mathcal{Q}_k$ admits a feasible $b$, so that $\mathcal{Q}_{k+1}=\emptyset$ ($H$ if none). At each tap position, the reachable stored energies form a finite union of intervals, which~\eqref{eq:bess-rec} propagates exactly for the given $B_t(\ell)$ (proof in~\proofsref{app:rec}). For example, Fig.~\ref{fig:mechanism}(c) illustrates this recursion. As over-voltage builds up, the required charging raises the reachable stored energies to the upper limit, until no reachable state admits a feasible net charge. Algorithm~\ref{alg:ott} summarizes the computation of Sections~\ref{sec:zt}--\ref{sec:bess}. Still, the interval model is only an approximation. Because $B_t^{\mathrm{AC}}(\ell)$ need not be an interval, $B_t(\ell)$ may contain unacceptable net charges and miss acceptable ones. Section~\ref{sec:outer} therefore certifies both $\ott\le\ott_{\mathrm{AC}}$ and $\ott\ge\ott_{\mathrm{AC}}$ per event.

\subsection{Lower and Upper Certificates}
\label{sec:outer}
For an event without volt-var, two certificates bound the exact OTT from below and above (details in \proofsref{app:cert}). The lower certificate checks one trajectory that keeps $\ott$ steps acceptable. Without a battery, this trajectory uses the witness dispatches of~\eqref{eq:witness} along a surviving tap path. With a battery, tracing~\eqref{eq:bess-rec} back from the last step gives the tap path and net charges. For each of these net charges, the certificate proposes a DER dispatch between the two extreme dispatches of Section~\ref{sec:bess}.  In both cases, the exact AC voltages $V$ of the non-slack buses are the fixed point of $\Phi(V)=V^{0}+Z\,\overline{(S/V)}$, with no-load voltages $V^{0}$, impedance matrix $Z$, and complex injections~$S$~\cite{bolognani2016,wang2018loadflow}. Around a numerical solution~$\hat{V}$ of any accuracy, a contraction bound encloses them by
\begin{equation}
|V-\hat{V}|\le(I-M)^{-1}\mathbf{1}\,\bigl\|\Phi(\hat{V})-\hat{V}\bigr\|_\infty,
\label{eq:encl}
\end{equation}
where the nonnegative matrix $M$ bounds the derivative of $\Phi$ in a box around~$\hat{V}$ that $\Phi$ maps into itself, and $\|M\|_\infty<1$. A step is certified if every monitored voltage, widened by~\eqref{eq:encl}, stays within its limits up to~$\varepsilon$.{}

 Using the branch-flow form~\cite{low2014}, the upper certificate shows that no admissible trajectory keeps more than $\tau^{+}$ steps acceptable. For the branch from bus~$\pi(c)$ to bus~$c$, with resistance $r_c$, reactance $x_c$, received power $P_c+\mathrm{j}Q_c$, and squared current~$\phi_c$, the squared voltages~$v$ satisfy linear power balances and
\begin{equation}
v_{\pi(c)}=v_c+2(r_cP_c+x_cQ_c)+(r_c^2+x_c^2)\phi_c.
\label{eq:bf}
\end{equation}
Without a battery, the certificate replaces the nonconvex relation $v_c\phi_c=P_c^2+Q_c^2$ by its tangent and secant envelopes~\cite{coffrin2016}. For each step $k$ and tap position $\ell$, called a node $(k,\ell)$, the resulting LP contains every acceptable AC operating point. If exact rational arithmetic on the solver's multipliers~\cite{rump2010} proves this LP infeasible, the node is \emph{excluded} as unacceptable. Running~\eqref{eq:recursion} over the remaining nodes gives~$\tau^{+}$.

With a battery, the upper certificate proves that every acceptable net charge lies in an outer interval $B_t^{+}(\ell)$, whose ends lie $10^{-7}$~MW beyond the roots of Section~\ref{sec:bess}. To certify the lower end, it compares every acceptable operating point with \emph{reference dispatches}, which have net charge~$b'$, all controllable EV clusters at full demand, and all controllable PV units on the edge $q_g=-\kappa_gp_g$. Subtracting the branch-flow equations of an acceptable operating point and of the AC solution of a reference dispatch, marked by a tilde, gives a linear system whose solution reads
\begin{equation}
v_i-\tilde{v}_i=\sum\nolimits_{n}\bigl(\sigma^{p}_{in}(p_n-\tilde{p}_n)+\sigma^{q}_{in}(q_n-\tilde{q}_n)\bigr),
\label{eq:secant}
\end{equation}
with the nodal injections $p_n+\mathrm{j}q_n$. These weights, the \emph{secant sensitivities}, hold exactly between distant points, unlike derivatives, and bounds on the system coefficients enclose them over all acceptable operating points and reference dispatches.
\begin{proposition}
\label{prop:order}
Consider a step, tap position, bus~$i$, and net charge~$b'$. Suppose that every reference dispatch has an AC solution, called a reference solution. Suppose also that the secant sensitivities of the squared voltage at bus~$i$ to the injections of the controllable DERs and the battery are nonnegative between every acceptable operating point with $b\le b'$ and every reference solution. If the voltage at bus~$i$ exceeds $\bar{y}_i+\varepsilon$ at every reference solution, no acceptable operating point has $b\le b'$.
\end{proposition}
The proposition holds because every admissible dispatch with $b\le b'$ injects at least as much power at every bus as some reference dispatch. By~\eqref{eq:secant} with nonnegative secant sensitivities, its voltage at bus~$i$ is then at least that at the corresponding reference solution, which exceeds the limit. Enclosures in outward-rounded interval arithmetic verify the conditions of the proposition (proof and verification in~\proofsref{app:order}). The upper end is certified likewise at the largest injections. Running~\eqref{eq:bess-rec} over these outer intervals then yields~$\tau^{+}$.

Let $\tau^{-}$ be the length of the certified trajectory. Then
\begin{equation}
\tau^{-}\le\ott_{\mathrm{AC}}\le\tau^{+}.
\label{eq:bracket}
\end{equation}
The left inequality holds because the certified trajectory is admissible and acceptable in the AC model. The right one holds because the remaining nodes and the outer intervals contain every acceptable choice, so the recursions~\eqref{eq:recursion} and~\eqref{eq:bess-rec} over them last at least as long as over the exact sets.
Hence, if the computed OTT reaches $\tau^{+}$ and its trajectory is certified, it is the exact OTT. Fig.~\ref{fig:mechanism}(b) illustrates the branch-flow certificate.

\section{Causal Attainment of the OTT}
\label{sec:theory}\label{sec:causal}

Since a controller with perfect forecasts can attain the OTT (Section~\ref{sec:def}), this section asks when a causal controller can attain it as well. Consider one battery in the interval model of Section~\ref{sec:bess}, with intervals $B_k(\ell)=B_{t_0+k}(\ell)$. These intervals already account for the dispatch of the controllable DERs, so a controller reduces to a policy that chooses the tap position and the net charge at each step. Such a policy is \emph{causal} if its choice at step~$k$ uses only the states up to step~$k$ and the intervals $B_j(\ell)$ with $j\le k$.

\begin{assumption}[One-sided stress]
\label{ass:onesided}
The intervals satisfy $B_k(\ell)=[\beta_k(\ell),\bar{P}_{\mathrm{b}}]$ for all $k$ and $\ell$, where $\beta_k(\ell)\in[-\bar{P}_{\mathrm{b}},\bar{P}_{\mathrm{b}}]\cup\{+\infty\}$ is nondecreasing in~$\ell$ and $+\infty$ marks an empty interval. Thus, additional charging and a lower tap position never make a step worse.
\end{assumption}

\tabbound\figsystems%
Assumption~\ref{ass:onesided} holds when only the upper voltage limit can bind, as during a midday PV peak. It fails under two-sided stress, when some steps also need discharge or a higher tap position to meet the lower limit. Under one-sided stress, a lower tap position reduces the charging that each step requires, and a lower stored energy leaves more room for later charging. Policy~G therefore lowers the tap position as fast as allowed and selects the smallest net charge that keeps the present step acceptable within the energy limits:
\begin{equation}
\ell_k^{\mathrm{G}}=\max(1,\ \ell_0-rk),\quad b_k^{\mathrm{G}}=\max\bigl(\beta_k(\ell_k^{\mathrm{G}}),\ \underline{b}(e_k)\bigr).
\label{eq:policyG}
\end{equation}

Policy~G fails at the first step $\tau_{\mathrm{G}}$ where $b_k^{\mathrm{G}}>\bar{b}(e_k)$ ($H$ if none). Along a given tap path, applying only the net-charge rule of~\eqref{eq:policyG} gives the \emph{least-net-charge} policy~L, which Section~\ref{sec:yardstick} evaluates. Theorem~\ref{thm:storage} states when policy~G attains the OTT and when no causal policy can.

\begin{theorem}
\label{thm:storage}
(a)~Under Assumption~\ref{ass:onesided}, policy~G attains the OTT of the interval model ($\tau_{\mathrm{G}}=\ott$) without any forecast. (b)~Without Assumption~\ref{ass:onesided}, no causal policy always attains the OTT, even with only a battery or only an OLTC. (c)~With two batteries, where a set of acceptable net-charge pairs replaces $B_k(\ell)$, no causal policy always attains the OTT, even when additional charging of either battery never makes a step worse.
\end{theorem}

Part~(a) holds because policy~G keeps the lowest reachable tap position and the least stored energy at every step. Under Assumption~\ref{ass:onesided}, these states leave the most room for later steps, so no admissible trajectory lasts longer. Parts~(b) and~(c) rest on pairs of input scenarios that agree up to some step but later require opposite actions. Examples are absorbing or releasing the full battery capacity, lowering or raising the tap position, and charging one battery or the other. A causal policy must act before it can tell the two scenarios apart, so it falls short of the OTT in one of them, whereas a policy with perfect forecasts prepares for each. Theorem~\ref{thm:storage} thus refines the two causes of Section~\ref{sec:def}. With one battery under one-sided stress, a violation before the OTT is due to the controller, since policy~G attains the OTT without forecasts. Otherwise, it can also be due to missing forecasts. The proofs are in~\proofsref{app:storage}.

\section{Case Studies}
\label{sec:cases}

 After Section~\ref{sec:setup} describes the test setup, Section~\ref{sec:validity} tests whether a closed-loop simulation with a separately implemented controller outlives the computed OTT, and measures how close the computed OTT is to the exact OTT. Finally, Section~\ref{sec:yardstick} evaluates how far practical tap and storage controls fall short of the OTT.
\subsection{Test Systems, Data, and Protocol}
\label{sec:setup}

\subsubsection{Systems}
System~M is the IEEE 33-bus feeder~\cite{baran1989} with ten PV plants (14~MW total, 3.8~times the peak load) and five EV charging clusters (1.9~MW). Its PV inverters provide reactive power up to 0.33~of their rating; this capability decreases at low output as in~\cite{ieee1547}. Located on a bus shared with other feeders, the OLTC has four positions between 1.005 and 1.0425\pu{} and moves at most one position per 15~min. System~T connects two such feeders to one OLTC bus with eight positions (0.955--1.0425\pu{}). Here, feeder~A is the feeder of System~M, whereas feeder~B carries twice the EV load and 0.35~of the PV capacity (4.9~MW). The two feeders thus pull the common bus voltage in opposite directions. System~I is the 44-bus low-voltage feeder \mbox{1-LV-semiurb4} of SimBench~\cite{simbench2020} with six PV units and seven EV loads, and a stress scenario doubles its PV capacity of 0.172~MW.

 Fig.~\ref{fig:systems} shows the assumed communication architectures. The case studies test failures of all 26 components of System~M (15 of them DER terminals), all 22 of System~I, and the 33 components of System~T other than DER terminals.
\subsubsection{Data}
For Systems~M and~T, PV availability comes from the 2025 regional production measured by the Belgian system operator~\cite{elia_pv} (2024 in a replication) and assigned by region to the ten plants. Loads follow SimBench profiles~\cite{simbench2020}, and EV demand uses SimBench profiles and public charging sessions~\cite{boulder_ev}.
 System~I uses irradiance measured at one site~\cite{srrl_bms} on 27~days, averaged to 15~min.

\subsubsection{Events and closed-loop judge}
Each campaign in Table~\ref{tab:bound} evaluates events $(j,t_0,m)$ on every day under the listed fallback modes. The volt-var curve uses the default Category~B voltages of~\cite{ieee1547} (dead band 0.98--1.02\pu{}). Systems~M and~T use hourly failure instants with a window of $H=48$ steps of 15~min (12~h), whereas System~I uses seven failure instants per day with a 6-h window. The voltage limits are 0.95 and 1.05\pu{} (at the 0.4-kV buses on System~I), with a violation tolerance of $\varepsilon=0.002$\pu{} The storage campaigns connect a 1-MW battery of 0.5, 1, or 2~MWh (0.95 charging and discharging efficiency, 10--90\% usable state of charge) at bus~17 of System~M on a dedicated link. Only System~M carries a battery; System~T serves to compare tap controls, and System~I to test an independent low-voltage feeder.

The criterion is tested against an AC closed-loop simulation, called the judge. In two control cycles per step, a centralized controller measures the voltages and re-dispatches the controllable DERs through an incremental LP. It keeps the voltages 0.004\pu{} inside the limits; this distance defines the controller margin, and a negative value allows a violation of that size. The OLTC follows a rule-based tap control, moving at most one position per step. The controller uses its own flat-start linear model, whereas the judge shares the AC power flow, DER, and fallback models with the criterion.

Let $\tj$, bounded by~\eqref{eq:bound}, denote the first step at which the violation~\eqref{eq:viol} of the judge exceeds~$\varepsilon$. An event is an \emph{exception} if the judge outlives the computed OTT ($\tj>\ott$). Because healthy operation slightly violates the limits at some steps on System~T, all other measures use $\tjn\ge\tj$, the first step at which the violation exceeds that of the healthy run on the same day by more than~$\varepsilon$. The two steps coincide on Systems~M and~I, and on System~T whenever $1\le\ott<H$. The judge \emph{attains} the OTT if $\tjn=\ott$; otherwise, its shortfall is $\ott-\tjn$. Attainment is reported for events with $1\le\ott<H$, because every controller attains an OTT of zero. An event with $\ott=H$ is \emph{recoverable}, and it is \emph{lost by the judge} if $\tjn<H$. All intervals are 95\% day-block bootstrap intervals. The case studies comprise more than 1.7~million distinct judge runs.

\subsection{Validation of the Computed OTT}
\label{sec:validity}

\figbound
\figcontrol
\subsubsection{Exceptions and the OLTC}
In Table~\ref{tab:bound}, the column ``Exceptions'' counts the events in which the judge outlives the OTT. This column is zero in every row, so no judge run without a battery outlives the OTT on Systems~M, T, and~I. Compared with 2275 under RTF, the volt-var row has 919 events with $1\le\ott<H$. In 86\% of these events, volt-var acts: at least one uncontrollable PV unit injects or absorbs reactive power before the first violation of the judge. Fig.~\ref{fig:bound}(a)--(c) plots $\tj$ against $\ott$ under RTF and HL: every event lies on or below the diagonal, whereas an exception would lie above it. With a battery, none of the 355\,872 judge runs outlives the OTT.

The criterion must include the OLTC. On System~M, a tap-blind criterion that freezes the tap at the failure instant finds 6442 (RTF) and 5598 (HL) critical events, yet the judge outlives it in 5008 and 5128 of them. In Fig.~\ref{fig:bound}(d), those events lie above the diagonal because, with the tap frozen, the criterion underestimates the OTT. On System~T, the judge outlives the tap-blind criterion in 36\,091 and 36\,890 events.

In Table~\ref{tab:bound}, the column ``Attained'' gives 92.9\% (RTF) and 93.3\% (HL) on System~M and 100\% on System~I. With volt-var, attainment drops to 78.0\% because the controller of the judge does not model the volt-var response. Two further tests lie outside Table~\ref{tab:bound}. First, on 24~days with volt-var, eight control cycles per step instead of two raise attainment from 76\% to 89\%. Second, with the 2024 PV data, attainment on System~M is 88.1\% (RTF) and 88.4\% (HL). By contrast, on System~T with rule-based tap control, Table~\ref{tab:bound} reports only about 30\%. Section~\ref{sec:yardstick} shows that this shortfall stems from the rule-based tap control, not from the criterion (Fig.~\ref{fig:control}(a)). 

\subsubsection{Non-ideal judges}
Further runs outside Table~\ref{tab:bound} degrade the judge on 61~days of System~M. These runs add over-voltage tripping of the uncontrollable PV units at 1.10\pu{} and, singly and together, 0.3\% measurement noise, telemetry loss from the failed zone, and a one-cycle actuation delay. They also replace the controller with a primal--dual controller of different structure. None of these non-ideal judges produces an exception. However, their attainment falls from 91\% to 88\% with noise, to about 60\% with telemetry loss, and below 5\% with all three imperfections or the primal--dual controller.

\subsubsection{Distance from the exact OTT}
The certificates of Section~\ref{sec:outer} measure how close the computed OTT is to the exact OTT $\ott_{\mathrm{AC}}$. They are evaluated on 331 critical events without a battery, sampled from the RTF and HL campaigns of Systems~M and~T. For each event, the enclosure certifies the witness trajectory of the criterion for $\ott$ steps, while the branch-flow certificate excludes every reachable node at step~$\ott$. On all 331 events, the certified bounds therefore coincide, $\ott_{\mathrm{AC}}=\ott$ (median 48~s per event), so no controller can outlive the computed OTT, whatever its model or forecasts.

 With a battery, both $\ott\le\ott_{\mathrm{AC}}$ and $\ott\ge\ott_{\mathrm{AC}}$ are certified per event (Section~\ref{sec:bess}).  Outside Table~\ref{tab:bound}, the three storage campaigns contain 64\,644 events with $\ott\ge1$. For each of them, the enclosure certifies a trajectory with $\ott$ acceptable steps, totaling 3\,088\,935 steps. Among these events, 676 are critical. On all 676, the upper certificate of Section~\ref{sec:outer} gives $\tau^{+}=\ott$ (median 0.1~s per event), so the computed OTT is exact on each. By contrast, a branch-flow relaxation of the same steps gives $\tau^{+}=\ott$ on only 442 of these critical events, because its loss envelopes admit charging that does not exist.
\figstorage
\subsection{The OTT as a Yardstick for Control}
\label{sec:yardstick}

\subsubsection{Tap control}
On System~T, the judge with the rule-based tap control attains the OTT in only about 30\% of the events over 181~days (Table~\ref{tab:bound}). To identify the cause, the same healthy runs are continued over 61~days under three tap controls. Besides the rule-based tap control, a coordinated tap control selects among the present and two adjacent tap positions using its own linear model. A myopic oracle tap control tests the same three positions on the AC plant within the step. Fig.~\ref{fig:control}(a) shows the cumulative distribution of the shortfall under RTF. Its value at zero shortfall is the attainment: 35.8\% with the rule-based, 84.4\% with the coordinated, and 83.4\% with the oracle tap control (HL: 34.7\%, 84.0\%, 82.2\%). For the last two, the criterion allows a tap move at step~0 (Section~\ref{sec:tap}); on the 756 RTF events counted either way, the rule-based and coordinated values are 35.4\% and 84.0\%. On these 61~days, the judge loses 1243 (RTF) and 1217 (HL) recoverable events with the rule-based tap control, but only 115 and 138 (last column of Table~\ref{tab:bound}) with the coordinated tap control. Because the oracle tap control does not improve on the coordinated tap control, the remaining shortfall on about 16\% of the events does not stem from model error within a step.

\subsubsection{Storage}
Fig.~\ref{fig:control}(b) follows a failure of AGG-A at 07:00 on System~M, where the 1-MWh battery extends the OTT from 3.25~h to 6.75~h. The least-net-charge policy~L runs at four control cycles per step with a controller margin of $-0.0018$\pu{}, allowing a violation just below~$\varepsilon$. It charges along the lower edge of the feasible net-charge band and attains the OTT. With the usual controller margin of 0.004\pu{}, however, it falls 0.75~h short. In contrast, an economic policy absorbs curtailed energy as it appears, fills the battery by mid-morning, and violates after 3.25~h, as if there were no battery.

Over 61~days (the 11 components other than DER terminals), the criterion evaluates all 16\,104 events per mode from identical states at the failure instant, with the battery and with it idle. The battery \emph{removes} 548 (RTF) and 483 (HL) critical events, making them recoverable. It \emph{delays} the violation of another 209 and 156 critical events by 2.2~h and 2.4~h on average.

On these 209 and 156 delayed events, the judge with policy~L at the controller margin of $-0.0018$\pu{} attains the OTT in 92.3\% and 92.9\% of them (intervals [77,~100] and [75,~100]) and is within one step on all of them. In contrast, the economic policy never attains the OTT on these events, falling 2.2~h and 2.4~h short on average. Fig.~\ref{fig:control}(c) varies the controller margin of policy~L under RTF. Here, an \emph{avoidable failure} is a recoverable event lost by the judge with policy~L although policy~L keeps it in the interval model. From $+0.004$ to $-0.001$\pu{}, attainment on the 209 events rises from 0\% to 61.7\%, while avoidable failures fall from 91 to 26. At $-0.0018$\pu{}, however, avoidable failures rise to 1686, most of them by less than 0.001\pu{} above~$\varepsilon$. The controller margin thus trades attainment against avoidable failures.

Over 31~days (Fig.~\ref{fig:storage}(a)), larger batteries remove more of the 446--448 critical events found with the battery held at zero power, so the effect of the battery grows with capacity. In contrast, an energy-blind analysis, treating the battery solely as a power source, finds only 13 for every capacity.

\subsubsection{One-sided and two-sided stress}
Theorem~\ref{thm:storage}(a) covers one-sided stress (Assumption~\ref{ass:onesided}), where only the lower end of the feasible net-charge band binds. Replayed on the computed intervals along its own rate-limited tap path, policy~G of~\eqref{eq:policyG} attains the OTT on all 372 critical events of the 1-MWh campaign. Assumption~\ref{ass:onesided} holds up to the OTT on 142 of these events, where the theorem guarantees attainment.

Policy~L is replayed in the interval model along the tap path of the judge over all events with $\ott\ge1$ (Fig.~\ref{fig:storage}(b)). On one-sided events, it never falls short of the OTT. Under two-sided stress, it falls short on 151 (RTF) and 149 (HL) recoverable events because the battery is empty when evening discharge is needed. Two other simple rules replayed in the same way (zero power whenever feasible and steering to half charge) fall short on different events. However, the best of the three rules, chosen per event in hindsight, never falls short. Which rule succeeds therefore depends on the direction of the coming stress, that is, on a forecast.

\section{Conclusion}
\label{sec:conclusion}
The outage-tolerance time (OTT) proposed in this paper separates the causes of a voltage violation after a communication failure. A violation before the OTT is due to how the resources are used, possibly for lack of forecasts, and a violation at the OTT to insufficient resources.

In closed-loop simulation, with and without local volt-var control, no run outlived the computed OTT. A tap-blind criterion, which freezes the tap at the failure instant, was outlived in thousands of events, so the OLTC must be part of the criterion. The certified lower and upper bounds coincided on all 331 sampled critical events without a battery and all 676 with a battery, so the computed OTT is exact on each.

On the two-feeder system, coordinated tap control attained the OTT in 84\% of the critical events, versus 35\% for rule-based tap control, and lost about a tenth as many recoverable events. On the 33-bus feeder, the least-net-charge policy with a controller margin allowing violations just below the tolerance attained the OTT in 92\% of the events whose violation a battery delays, whereas an economic policy attained it in none. In the interval model, the causal policy of fastest tap descent and least net charge attained the OTT on all critical events with a 1-MWh battery. Under two-sided stress, each tested causal battery rule lost some recoverable events. The best rule depended on the direction of the coming stress, that is, on a forecast.

A limitation is that the feeder is modeled as balanced with constant-power loads, whereas low-voltage feeders are often unbalanced. Future work should extend the criterion and its certificates to unbalanced feeders, and the certificates to local volt-var control.

\appendices

\section{Proofs for the Recursions of Sections~\ref{sec:tap} and~\ref{sec:bess}}
\label{app:rec}
\emph{Proof of Proposition~\ref{prop:tap}:} Call a tap path $(\ell_0,\dots,\ell_k)$ \emph{valid} if $|\ell_i-\ell_{i-1}|\le r$ for $1\le i\le k$ and $\ell_i\in\mathcal{A}_i$ for $0\le i\le k$. The claim is that $\mathcal{S}_k$ is the set of the last positions of the valid tap paths of length $k+1$. For $k=0$, the only tap path is $(\ell_0)$, which is valid if and only if $\ell_0\in\mathcal{A}_0$. For $k\ge1$, a tap path ending at $\ell$ is valid if and only if $\ell\in\mathcal{A}_k$ and its first $k$ positions form a valid tap path ending at some $\ell'$ with $|\ell-\ell'|\le r$. By the induction hypothesis, these $\ell'$ are the elements of $\mathcal{S}_{k-1}$, which gives~\eqref{eq:recursion}. Without a battery, the dispatches of different steps are chosen independently. A trajectory that keeps steps $0,\dots,k$ acceptable therefore exists if and only if a valid tap path of length $k+1$ exists, i.e., $\mathcal{S}_k\ne\emptyset$. By~\eqref{eq:recursion}, an empty $\mathcal{S}_k$ makes all later sets empty. Hence, the longest acceptable trajectory covers the steps before the first empty set within the window.\hfill$\blacksquare$

The next lemma shows that the recursion~\eqref{eq:bess-rec} can be evaluated on interval ends. The stored energy changes by $f(e,b)=e+g(b)$ with $g(b)=\Delta(\eta\,b^{+}-b^{-}/\eta)$, which is continuous and increasing. The limits $\underline{b}(e)$ and $\bar{b}(e)$ of Section~\ref{sec:bess} are continuous and nonincreasing in~$e$, and $\underline{b}(e)\le0\le\bar{b}(e)$.

\begin{lemma}
\label{lem:energy}
For every $k$ and tap position~$\ell$, the stored energies $\{e:(\ell,e)\in\mathcal{Q}_k\}$ form a finite union of closed intervals. The recursion~\eqref{eq:bess-rec} maps each interval $\mathcal{I}$ of stored energies at tap position $\ell$ to the empty set if no pair $(e,b)$ with $e\in\mathcal{I}$ is feasible. Otherwise, it maps $\mathcal{I}$ to one closed interval, whose ends are the minimum and the maximum of $f$ over the feasible pairs.
\end{lemma}
\begin{IEEEproof}
The set $\mathcal{Q}_0$ is a single point. Let $\mathcal{I}$ be a closed interval of stored energies at tap position $\ell$ and step~$k$, and let $B_{t_0+k}(\ell)=[\beta,\bar{\beta}]$. If this interval is empty, $\mathcal{I}$ has no successor. If it is nonempty, a pair $(e,b)$ with $e\in\mathcal{I}$ is feasible if and only if $\max\bigl(\beta,\underline{b}(e)\bigr)\le b\le\min\bigl(\bar{\beta},\bar{b}(e)\bigr)$. Because $\beta\le\bar{\beta}$ and $\underline{b}(e)\le\bar{b}(e)$, such a $b$ exists if and only if $\beta\le\bar{b}(e)$ and $\underline{b}(e)\le\bar{\beta}$. Both limits are continuous and nonincreasing in~$e$. The first condition therefore holds on a closed set of the form $e\le e'$ and the second on a closed set of the form $e\ge e''$. Hence, the stored energies in $\mathcal{I}$ that admit a feasible $b$ form a closed interval~$\mathcal{J}$, which may be empty. If $\mathcal{J}$ is empty, $\mathcal{I}$ has no successor. Otherwise, the feasible pairs are the points between the graphs of two continuous functions over~$\mathcal{J}$. This set is nonempty, compact, and connected, and $f$ is continuous, so its image is a closed interval. The next set $\mathcal{Q}_{k+1}$ collects these images for the finitely many tap positions $\ell$, intervals $\mathcal{I}$, and positions $\ell'$ with $|\ell'-\ell|\le r$.
\end{IEEEproof}

\section{Certificates of Section~\ref{sec:outer}}
\label{app:cert}
\subsection{Enclosure of the Lower Certificate}
Let $V^{0}$ be the no-load voltages and $Z$ the impedance matrix of the non-slack buses. The power flow is then the fixed point $V=V^{0}+Z\,\overline{(S/V)}$ of the complex injections~$S$~\cite{bolognani2016,wang2018loadflow}. Fix a step, a tap position, and a dispatch of the controllable DERs, and let $S(b)$ be the complex injections with the battery at net charge~$b$. $S(b)$ differs from $S(b_a)$ only at the battery bus, by $b_a-b$. Let $\hat{V}$ be a numerical solution at~$b_a$, and let $R>0$ with $\mu_j=|\hat{V}_j|-R>0$. Let the index $\mathrm{b}$ denote the battery bus, and define
\begin{align*}
M&=|Z|\operatorname{diag}\bigl((|S_j(b_a)|+\bar{P}_{\mathrm{b}}\mathbf{1}\{j=\mathrm{b}\})/\mu_j^2\bigr),\quad q=\|M\|_\infty,\\
\eta_0&=\bigl\|V^{0}+Z\,\overline{(S(b_a)/\hat{V})}-\hat{V}\bigr\|_\infty,\qquad \zeta=|Z_{\cdot,\mathrm{b}}|/\mu_{\mathrm{b}},
\end{align*}
where $q<1$ is required, $\eta_0$ is the residual of the numerical solution, and $\zeta$ is a vector. Below, $\mathbf{1}$ is the vector of ones and $\rho(M)$ the spectral radius of~$M$.

\begin{lemma}
\label{lem:cert}
If $\eta_0+qR+h\max_i\zeta_i\le R$, then for every $b$ with $|b-b_a|\le h\le\bar{P}_{\mathrm{b}}$ the power flow with the battery at $b$ has exactly one solution $V(b)$ in the box $|V_i-\hat{V}_i|\le R$, and componentwise
$|V(b)-\hat{V}|\le(I-M)^{-1}\bigl(\eta_0\mathbf{1}+\zeta\,|b-b_a|\bigr)$.
\end{lemma}
\begin{IEEEproof}
Let $\Phi_b(V)=V^{0}+Z\,\overline{(S(b)/V)}$. Inside the box, $|1/V_j-1/\hat{V}_j|\le|V_j-\hat{V}_j|/\mu_j^2$. Hence, componentwise, $|\Phi_b(V)-\hat{V}|\le\eta_0\mathbf{1}+M|V-\hat{V}|+\zeta|b-b_a|\le R\mathbf{1}$ and $|\Phi_b(V)-\Phi_b(V')|\le M|V-V'|$. The map $\Phi_b$ thus maps the box into itself and contracts in the maximum norm, so Banach's theorem gives a unique fixed point~\cite{wang2018loadflow}. Subtracting $V(b)=\Phi_b(V(b))$ and $\hat{V}$ gives $|V(b)-\hat{V}|\le\eta_0\mathbf{1}+M|V(b)-\hat{V}|+\zeta|b-b_a|$, and $(I-M)^{-1}\ge0$ because $M\ge0$ and $\rho(M)\le q<1$.
\end{IEEEproof}

\begin{corollary}
\label{cor:cover}
Let $\psi_i(\hat{V})=\max(|\hat{V}_i|-\bar{y}_i,\underline{y}_i-|\hat{V}_i|)$ for the monitored buses. If, under the conditions of Lemma~\ref{lem:cert}, $\psi_i(\hat{V})+[(I-M)^{-1}(\eta_0\mathbf{1}+\zeta h)]_i\le\varepsilon$ for every monitored~$i$, then $[b_a-h,b_a+h]\cap[-\bar{P}_{\mathrm{b}},\bar{P}_{\mathrm{b}}]\subseteq B_t^{\mathrm{AC}}(\ell)$. With $h=0$, the step is certified at~$b_a$. A union of such intervals that covers $B_t(\ell)$ proves $B_t(\ell)\subseteq B_t^{\mathrm{AC}}(\ell)$.
\end{corollary}
\begin{IEEEproof}
The dispatch is kept for every $b$ in the interval, so it is a witness, and $\bigl||V_i(b)|-|\hat{V}_i|\bigr|\le|V_i(b)-\hat{V}_i|$ bounds every monitored voltage by the enclosure of Lemma~\ref{lem:cert}.
\end{IEEEproof}

A step of the trajectory is certified by Corollary~\ref{cor:cover} with $h=0$. Without a battery, the same statements hold with the battery terms removed.

\emph{Floating-point evaluation.} $M$, $\eta_0$, $\zeta$, $h$, and $\psi_i$ are enclosed in outward-rounded interval arithmetic. The inputs are the exact rational network, the exact rational sums of the injections, and the numerical anchor~$\hat{V}$. In the exact rational network, the series data are exact decimals, $Z$ is inverted in rational arithmetic and enclosed outward, and the no-load voltage $V^{0}$ equals the tap voltage at every bus. The product $(I-M)^{-1}\varrho$ with a nonnegative vector $\varrho$ is bounded by a floating-point solution $u$ plus the enclosed $\|\varrho-(I-M)u\|_\infty/(1-q)$. This bound is valid because $(I-M)^{-1}\ge0$ is nondecreasing in $M$ and~$\varrho$~\cite{rump2010}. Energy limits and tap paths are checked exactly.

\subsection{Outer Model of the Upper Certificate Without a Battery}
The branch-flow form of the radial feeder~\cite{low2014} uses the squared voltages~$v$, the receiving-end flows $P,Q$, and the squared branch currents~$\ell_{ij}$ of the branches $(i,j)$, with series impedance $z_{ij}=r_{ij}+\mathrm{j}x_{ij}$. In these variables, the power balances and the voltage drops $v_i-v_j=2(r_{ij}P_{ij}+x_{ij}Q_{ij})+|z_{ij}|^2\ell_{ij}$ are linear. The injections, the capabilities, and the fallback are linear as in~\eqref{eq:lp}. Only $v_j\ell_{ij}=P_{ij}^2+Q_{ij}^2$ is non-convex. Within variable bounds that contain every acceptable AC operating point, this equation is replaced by its tangent and secant envelopes~\cite{mccormick1976,coffrin2016}. This gives an LP that contains every AC operating point of the step with a violation of at most~$\varepsilon$.

To test whether this LP is feasible, all constraints except the variable bounds are relaxed by one common slack, and this slack is minimized. If a positive lower bound on the minimum slack is certified, the LP is infeasible, and the node is excluded. The bound is evaluated in exact rational arithmetic from the solver's multipliers~\cite{rump2010}. The variable bounds are narrowed by certified bound tightening.

\begin{figure*}[!t]
\centering
\fig{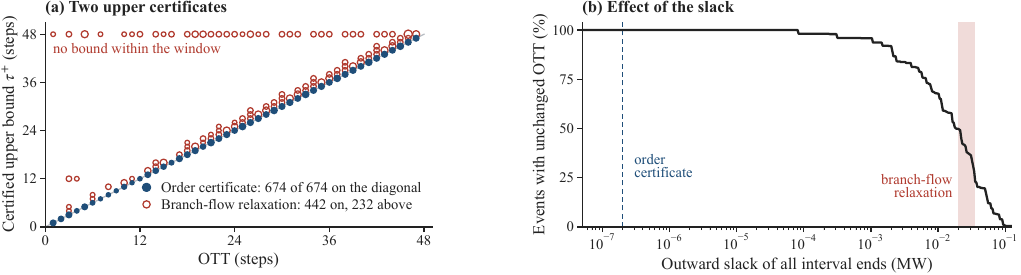}
\caption{Tightness of the upper certificate with a battery. (a)~Certified upper bound $\tau^{+}$ of the branch-flow relaxation and of the order certificate against the OTT; the marker area grows with the number of events. (b)~Share of the critical events whose OTT is unchanged when all interval ends are moved outward by a common slack.}
\label{fig:bracket}
\end{figure*}

\subsection{Order Certificate of the Interval Ends}
\label{app:order}
The certificate uses the branch-flow form of the radial feeder~\cite{low2014}, with series branches only and the tap voltage at the root. Let $\pi(c)$ denote the parent of bus~$c$, $\mathcal{C}(j)$ the children of bus~$j$, and $z_c=r_c+\mathrm{j}x_c$ the impedance of the branch between $c$ and $\pi(c)$, with $r_c,x_c\ge0$. For a power flow solution with nonzero voltages, let $P_c+\mathrm{j}Q_c$ be the power received at bus~$c$ from this branch, $v_c$ the squared voltage of bus~$c$, and $\phi_c=(P_c^2+Q_c^2)/v_c$ the squared branch current. With the nodal injections $p_j+\mathrm{j}q_j$,
\begin{align}
P_j&=-p_j+\!\!\sum_{c\in\mathcal{C}(j)}\!\!(P_c+r_c\phi_c),\nonumber\\
Q_j&=-q_j+\!\!\sum_{c\in\mathcal{C}(j)}\!\!(Q_c+x_c\phi_c),\label{eq:bf-bal}\\
v_{\pi(c)}&=v_c+2(r_cP_c+x_cQ_c)+|z_c|^2\phi_c.\label{eq:bf-drop}
\end{align}
These equations hold for every power flow solution with nonzero voltages, so the certificate does not assume that the solution is unique.

\begin{lemma}[Secant system]
\label{lem:secant}
Consider two power flow solutions at the same tap position, the second marked by a tilde. Let $\delta^{P}_c=\tilde{P}_c-P_c$, $\delta^{Q}_c=\tilde{Q}_c-Q_c$, $\delta^{v}_c=v_c-\tilde{v}_c$, $\Delta p_j=p_j-\tilde{p}_j$, and $\Delta q_j=q_j-\tilde{q}_j$. With $A_c=(P_c+\tilde{P}_c)/v_c$, $B_c=(Q_c+\tilde{Q}_c)/v_c$, and $L_c=\tilde{\phi}_c/v_c$,
\begin{align*}
\delta^{P}_j&=\Delta p_j+\!\!\sum_{c\in\mathcal{C}(j)}\!\!\bigl[(1+r_cA_c)\delta^{P}_c+r_cB_c\delta^{Q}_c+r_cL_c\delta^{v}_c\bigr],\\
\delta^{Q}_j&=\Delta q_j+\!\!\sum_{c\in\mathcal{C}(j)}\!\!\bigl[x_cA_c\delta^{P}_c+(1+x_cB_c)\delta^{Q}_c+x_cL_c\delta^{v}_c\bigr],\\
\delta^{v}_c&=\delta^{v}_{\pi(c)}+(2r_c+|z_c|^2A_c)\delta^{P}_c+(2x_c+|z_c|^2B_c)\delta^{Q}_c\\
&\quad+|z_c|^2L_c\delta^{v}_c,
\end{align*}
where $\delta^{v}_{\pi(c)}=0$ if $\pi(c)$ is the root.
\end{lemma}
\begin{IEEEproof}
By direct computation, $\phi_c-\tilde{\phi}_c=-A_c\delta^{P}_c-B_c\delta^{Q}_c-L_c\delta^{v}_c$. Subtracting~\eqref{eq:bf-bal} and~\eqref{eq:bf-drop} of the two solutions and inserting this identity gives the three equations.
\end{IEEEproof}

The system of Lemma~\ref{lem:secant} reads $y=N(\theta)y+u$. Here, $y$ collects the differences $\delta^{P}_c,\delta^{Q}_c,\delta^{v}_c$, the vector $u$ contains the increments $\Delta p_j,\Delta q_j$ and zeros in the voltage rows, and $N$ is affine in $\theta=(A_c,B_c,L_c)_c$. If $I-N(\theta)$ is nonsingular, then $\delta^{v}_i=\sum_j(\sigma^{p}_{ij}\Delta p_j+\sigma^{q}_{ij}\Delta q_j)$. The coefficients $\sigma^{p}_{ij}$ and $\sigma^{q}_{ij}$ are called the \emph{secant sensitivities} of the squared voltage of bus~$i$ to the nodal injections for this pair of solutions. Unlike derivatives, they relate two solutions that may lie far apart.

\begin{lemma}[Enclosure]
\label{lem:encl}
Let $N(\theta)$ lie entrywise in $[\underline{N},\bar{N}]$ for all $\theta$ in a box. Let $W$ be any square matrix, and let $G$ be an entrywise upper bound of $|I-W(I-N)|$ over $[\underline{N},\bar{N}]$. If $Gs<s$ for some vector $s>0$, then $I-N(\theta)$ is nonsingular on the box. Moreover, the solution of $y=N(\theta)y+e$ satisfies $|y-We|\le G(I-G)^{-1}|We|$ for every vector~$e$.
\end{lemma}
\begin{IEEEproof}
Let $D=I-W(I-N)$. Because $|D|\le G$ and $Gs<s$ with $s>0$, the maximum norm of $D$ weighted by $s$ is below one~\cite{rump2010}. Hence $W(I-N)=I-D$ is nonsingular, and so is its factor $I-N$. From $W(I-N)y=We$ it follows that $|y|\le|We|+G|y|$. Therefore $|y|\le(I-G)^{-1}|We|$, because $(I-G)^{-1}=\sum_kG^k\ge0$, and $|y-We|\le G|y|$.
\end{IEEEproof}

With unit vectors~$e$, Lemma~\ref{lem:encl} encloses the secant sensitivities of every pair of solutions whose coefficients lie in the box. The box of $\theta$ is obtained for each solution separately. Suppose that the nodal injections of a solution lie in a box and that its voltages are at least $\underline{V}>0$ at every bus. In a pass from the leaves to the root,~\eqref{eq:bf-bal} then bounds its flows. The flow $P_c$ lies between the least net load of the subtree of~$c$ and its largest net load plus the active losses $r_d\phi_d$ of the branches below~$c$, with $0\le\phi_d\le(\max P_d^2+\max Q_d^2)/\underline{V}^2$. The flow $Q_c$ is bounded likewise with the reactive losses $x_d\phi_d$. The flow boxes of the two solutions, an enclosure of the squared voltages of the first, and the bounds of $\tilde{\phi}_c$ of the second give the box of~$\theta$.

\emph{Reference dispatches.} Let $\hat{p}_g=\min(\bar{P}_g,a_{g,t})$ be the largest active power of DER~$g$, and order the pairs $(p,q)$ componentwise. The capability set of a PV unit is contained in $\mathcal{E}_g+\mathbb{R}_{+}^{2}$, where $\mathcal{E}_g=\{(p,-\kappa_gp):0\le p\le\min(\hat{p}_g,\bar{Q}_g/\kappa_g)\}$. Indeed, for $(p,q)$ in the capability set, $p'=\min(p,\bar{Q}_g/\kappa_g)$ satisfies $p'\le p$ and $-\kappa_gp'=-\min(\bar{Q}_g,\kappa_gp)\le q$. An EV cluster injects at least $-\hat{p}_g$, and a battery with $b\le b'$ injects at least $-b'$. Let $\mathcal{E}(b')$ be the set of dispatches with every controllable PV unit in $\mathcal{E}_g$, every controllable EV cluster at $\hat{p}_g$, and net charge~$b'$. Every admissible dispatch with $b\le b'$ then injects, at every bus, at least as much active and reactive power as some dispatch of $\mathcal{E}(b')$. This also holds at a bus with several devices, because their differences add.

\emph{Verification of Proposition~\ref{prop:order}.} For a bus~$i$ and a net charge~$b'$, the proposition is verified in four steps. If a step fails, the end is not certified.

\emph{1) Reference solutions:} The contraction argument of Lemma~\ref{lem:cert} also holds when the injections range over a set instead of an interval of net charges. Let $\hat{V}$ be a numerical solution for one dispatch of $\mathcal{E}(b')$, and let the residual $\eta_0$ and the matrix $M$ be bounded over all dispatches of $\mathcal{E}(b')$. If $\eta_0+qR\le R$ with $q=\|M\|_\infty<1$, every dispatch of $\mathcal{E}(b')$ has exactly one solution in the box $|V_j-\hat{V}_j|\le R$. These are the reference solutions. The box gives a lower bound $\underline{V}$ of their voltages. Their squared voltages are then enclosed by $v^{\mathrm{lin}}_c-\omega_c\le\tilde{v}_c\le v^{\mathrm{lin}}_c$. Here, $v^{\mathrm{lin}}_c$ follows from~\eqref{eq:bf-bal} and~\eqref{eq:bf-drop} without the terms in~$\phi$ and is affine in the injections. The term $\omega_c$ adds, for every branch~$e$ between the root and~$c$, the bound of $|z_e|^2\phi_e+2r_e\sum_dr_d\phi_d+2x_e\sum_dx_d\phi_d$, where $d$ runs over the branches below~$e$.

\emph{2) Order:} Lemma~\ref{lem:encl} is applied to the pairs formed by any acceptable solution with $b\le b'$ (first) and any reference solution (second). The first solution is bounded by the capability sets, by $-\bar{P}_{\mathrm{b}}\le b\le b'$, and by the voltage limits, which hold at every bus of an acceptable solution. The second is bounded as in step~1 and need not be acceptable. The enclosed $\sigma^{p}_{ij}$ must be nonnegative at the buses of the controllable DERs and of the battery, and the enclosed $\sigma^{q}_{ij}$ at the buses of the controllable PV units. The squared voltage of bus~$i$ at an acceptable solution is then at least that at the reference solution whose injections are no larger.

\emph{3) Lowest reference voltage:} Along $\mathcal{E}_g$, the squared voltage of bus~$i$ changes by $\sigma^{p}_{in}-\kappa_g\sigma^{q}_{in}$ per unit of~$p_g$, where $n$ is the bus of unit~$g$. Lemma~\ref{lem:encl} is applied to all pairs of reference solutions and encloses this slope. Every unit whose slope has a determined sign can be moved to the end of $\mathcal{E}_g$ with the lower voltage, one unit after the other, without raising the voltage of bus~$i$. The set $\mathcal{E}(b')$ is then restricted to these ends, and the enclosure is repeated until every unit is fixed. The remaining dispatch $x^{\circ}$ has the lowest voltage of bus~$i$ over $\mathcal{E}(b')$.

\emph{4) Exclusion:} The solution at $x^{\circ}$ is enclosed by Lemma~\ref{lem:cert} and checked to lie in the box of step~1, so that it is the reference solution. If the lower bound of its voltage at bus~$i$ exceeds $\bar{y}_i+\varepsilon$, no acceptable operating point has $b\le b'$.

For the upper end, the capability sets have a greatest element. Every controllable PV unit operates at $(\hat{p}_g,\min(\bar{Q}_g,\kappa_g\hat{p}_g))$ and every controllable EV cluster at zero. This dispatch with net charge $b''$ is the only reference, so step~3 is not needed. Step~2 is repeated for the acceptable solutions with $b''\le b\le\bar{P}_{\mathrm{b}}$, whose injections are no larger than those of the reference. If the upper bound of the reference voltage at bus~$i$ lies below $\underline{y}_i-\varepsilon$, no acceptable operating point has $b\ge b''$.

\emph{Floating-point evaluation.} The branch data are exact rationals, and the fixed nodal injections, the device data, and the battery data are the stored binary values. The boxes, the matrix~$G$, the check $Gs<s$, and the bound of Lemma~\ref{lem:encl} are evaluated in outward-rounded interval arithmetic. The matrix~$W$, the vector~$s$, and the numerical solutions are approximations that need not be accurate. The net charges $b'$ and $b''$ are binary numbers $10^{-7}$~MW outside the roots found in floating point, and the exclusion is proved for these numbers themselves. A cell without any acceptable net charge is certified with $b'=\bar{P}_{\mathrm{b}}$. An end that is not certified keeps the power limit. The recursion~\eqref{eq:bess-rec} over the outer intervals is evaluated in exact rational arithmetic.

Fig.~\ref{fig:bracket} compares this certificate with the relaxation.
\subsection{Tightness of the Upper Certificate with a Battery}
\label{app:bracket}
Fig.~\ref{fig:bracket}(a) compares two upper certificates on the 674 critical storage events on which both were evaluated: the order certificate of Proposition~\ref{prop:order} and the branch-flow relaxation of Section~\ref{sec:outer}, applied to the same steps with certified bound tightening. The other two critical events had an OTT of zero with the earlier interval ends described below, so the relaxation was not run on them. The order certificate places every event on the diagonal. The relaxation took a median of 7~min per event. It gives $\tau^{+}=\ott$ on 442 events (66\%), lies within two steps on 595, and gives no bound within the window on 74. At the critical steps, its outer interval ends lie mostly 0.02--0.035~MW beyond those of the criterion, and on 12 probed cells a spatial partition of depth four moves them by at most 0.0054~MW. The cause is the envelope of the line losses, which admits charging that does not exist. The outer ends of the order certificate lie about $2\times10^{-7}$~MW beyond those of the criterion.

Fig.~\ref{fig:bracket}(b) shows why this slack decides the result. When all interval ends are moved outward by a common slack, the OTT of the interval model stays unchanged on 96\% of the critical events at $10^{-3}$~MW, on 68\% at $10^{-2}$~MW, and on 28\% at $3.5\times10^{-2}$~MW. A violation becomes unavoidable when the energy to be absorbed exceeds the usable stored energy by a few kilowatt-hours. A slack of a few tens of kilowatts per step hides this excess.

The ends of the criterion matter in the same way. If they are computed by two LPs of the form~\eqref{eq:lp} with a tolerance of $2\times10^{-4}$\pu{} instead of the root search of Section~\ref{sec:bess}, they lie about 0.003~MW inside the ends at the extreme dispatches. With those ends, the OTT is one step shorter on 44 events. On three further events it is 44 or 47~steps shorter, because the LPs find no acceptable dispatch at a step that has one.

\section{Proof of Theorem~\ref{thm:storage}}
\label{app:storage}
(a)~Let $\pi$ be any policy, possibly with perfect forecasts, that keeps steps $0,\dots,T-1$ acceptable from $(\ell_0,e_0)$. Its tap path satisfies $\ell_k^{\pi}\ge\max(1,\ell_0-rk)=\ell_k^{\mathrm{G}}$. By induction, policy~G keeps these steps acceptable with $e_k^{\mathrm{G}}\le e_k^{\pi}$. Suppose $e_k^{\mathrm{G}}\le e_k^{\pi}$. By the nesting of Assumption~\ref{ass:onesided}, the acceptability of $\pi$, and $\bar{b}$ nonincreasing in $e$,
\begin{equation*}
\beta_k(\ell_k^{\mathrm{G}})\le\beta_k(\ell_k^{\pi})\le b_k^{\pi}\le\bar{b}(e_k^{\pi})\le\bar{b}(e_k^{\mathrm{G}}),
\end{equation*}
so $b_k^{\mathrm{G}}\in B_k(\ell_k^{\mathrm{G}})\cap[\underline{b}(e_k^{\mathrm{G}}),\bar{b}(e_k^{\mathrm{G}})]$ and step $k$ is acceptable under~G. Since $\beta_k\ge-\bar{P}_{\mathrm{b}}$, the next energy of~G is $F(e_k^{\mathrm{G}},\beta_k(\ell_k^{\mathrm{G}}))$ with $F(e,\beta)=\max\bigl(\underline{e},e+g(\beta)\bigr)$, which is nondecreasing in both arguments. Hence,
\begin{equation*}
e_{k+1}^{\mathrm{G}}\le F(e_k^{\pi},\beta_k(\ell_k^{\pi}))\le\max\bigl(\underline{e},e_k^{\pi}+g(b_k^{\pi})\bigr)=e_{k+1}^{\pi},
\end{equation*}
because $b_k^{\pi}\ge\beta_k(\ell_k^{\pi})$ and $e_{k+1}^{\pi}\ge\underline{e}$. Taking for $\pi$ a trajectory that attains the OTT of the interval model gives $\tau_{\mathrm{G}}\ge\ott$. Conversely, the trajectory of~G is admissible in that model, so $\tau_{\mathrm{G}}\le\ott$.

(b)~\emph{Battery.} Let $\eta=1$, $0<E=\bar{e}-\underline{e}\le\bar{P}_{\mathrm{b}}\Delta$, $e_0=\underline{e}+E/2$, $H\ge2$, and one tap position. All steps but step~1 are unconstrained, $B_k=[-\bar{P}_{\mathrm{b}},\bar{P}_{\mathrm{b}}]$. At step~1, scenario~A requires absorbing $E$, $B_1=[E/\Delta,\bar{P}_{\mathrm{b}}]$, and scenario~B requires releasing it, $B_1=[-\bar{P}_{\mathrm{b}},-E/\Delta]$. A policy with perfect forecasts empties the battery at step~0 in~A and fills it in~B, so the OTT equals $H$ in both scenarios. A causal policy fixes $e_1$ without knowing the scenario. Scenario~A requires $e_1=\underline{e}$ and scenario~B requires $e_1=\bar{e}$, so the policy fails at step~1 in one of them.

\emph{Tap changer.} Let $\mathcal{L}=\{1,\dots,4\}$, $r=1$, $\ell_0=3$, $H\ge3$, and no battery. Steps 0 and~1 accept every position. At step~2, scenario~A accepts only position~1 and scenario~B only position~4. Later steps are unconstrained. The paths $(3,2,1,\dots)$ and $(3,3,4,\dots)$ survive the window in A and~B, respectively. A causal policy fixes $\ell_1$ before the scenarios differ. It reaches position~1 only from $\ell_1\le2$ and position~4 only from $\ell_1\ge3$, so it fails at step~2 in one scenario.

\figranking
(c)~Let two batteries, with net charges $b^{(1)},b^{(2)}$, energies $e^{(1)},e^{(2)}$, $\underline{e}=0$, capacity $0<E\le\bar{P}_{\mathrm{b}}\Delta$ each, and $\eta=1$, start empty, with $H\ge2$. Step~0 requires a total absorption $b^{(1)}+b^{(2)}\ge E/\Delta$. At step~1, scenario~A requires $b^{(1)}\ge E/\Delta$ and scenario~B requires $b^{(2)}\ge E/\Delta$. Later steps are unconstrained. All these sets are upper-closed in each net charge. A policy with perfect forecasts charges battery~2 at step~0 in~A and battery~1 in~B. A causal policy ends step~0 with $e^{(1)}+e^{(2)}\ge E$, whereas A requires $e^{(1)}=0$ and B requires $e^{(2)}=0$. It therefore fails at step~1 in one scenario.\hfill$\blacksquare$

\section{Repair-Aware Ranking of Communication Components}
\label{app:ranking}
This appendix reports a further use of the OTT that the journal version omits: ranking the communication components by the risk of a violation before repair. The results come from the campaigns of Section~\ref{sec:setup} without a battery.

\emph{Risk.} Component~$j$ fails at a rate of $\lambda_j$ per year, and its repair lasts $D_j$ hours, with survival function $\bar{F}_j(x)=\Pr(D_j>x)$. Let $T_j(d,t_0)$ denote the time to violation after a failure of $j$ at $t_0$ on day~$d$ ($H$ if none). The failure causes a violation if $T_j<H$ and the repair takes longer than $T_j\Delta$. The repair-aware risk of $j$ is
\begin{equation}
R_j=\lambda_j\,\mathbb{E}_{d,t_0}\Bigl[\bar{F}_j\bigl(T_j(d,t_0)\,\Delta\bigr)\,\mathbf{1}\{T_j(d,t_0)<H\}\Bigr],
\label{eq:risk}
\end{equation}
where the expectation is over days $d$ and failure instants $t_0$. A whole-day index~\cite{lu2023} applies each failure to the whole day and weights the accumulated violation by the unavailability of the component, which is linear in the repair time. In contrast, \eqref{eq:risk} is resolved by failure instant and nonlinear in the repair time: a component always repaired before the violation starts carries no risk, however often it fails.

\emph{Realized and predicted risk.} The risk~\eqref{eq:risk} is evaluated per failure hour and averaged. The realized risk takes $T_j=\tjn$ from the judge on realized inputs. The criterion predicts it with the OTT computed on the day-ahead forecast. A signed variant $z_t^{\pm}(\ell)$ of $z_t(\ell)$ lets the violation become negative, where it measures the margin to the limits. On System~T, the predicted OTT uses $z_t^{\pm}$ clipped at zero, and the day score $\max_t\min_\ell z_t^{\pm}(\ell)$ of component~$j$ on the forecast of day~$d$ identifies critical pairs $(j,d)$ a day ahead. Two proxies evaluated on the same forecast serve as references: the voltage sensitivity times the forecast output of the uncontrollable PV units (PV-only proxy) or of all uncontrollable DERs including EV chargers (two-sided proxy). The criterion and both proxies start from the same state at the failure instant, taken from the realized healthy run, so under HL the proxies use the held commands of the uncontrollable DERs. Each proxy is converted into a time by one threshold per tap position at the failure instant, tuned on the judge runs of half of the days.

\emph{Parameters and data sets.} Nominal failure rates and repair times follow~\cite{liu2022csee}: 0.031~yr$^{-1}$ and 2~h for aggregation switches, 0.028~yr$^{-1}$ and 6~h for field units, and 0.007~yr$^{-1}$ and 5~h for terminals; the vendor-cloud values (0.05~yr$^{-1}$, 4~h) are assumed. Unless stated otherwise, the repair duration equals the repair time. On System~M, the seven field units each serve the DERs of neighboring buses and are named after them (e.g., TTU-16/17/18), and CLOUD denotes the vendor cloud that serves the four PV units of one vendor (buses 10, 18, 25, and~32). The ranking is evaluated on four data sets, each under RTF and HL: System~M with the 2025 and the 2024 data (``Main''), System~T (``Two feeders''), and System~T with a second configuration of feeder~B, which carries 0.9~of the load and 0.25~of the PV (``Second config.'').

\emph{Ranking quality.} On System~T under RTF (Fig.~\ref{fig:ranking}(a)--(c)), the realized risk is concentrated on the aggregation switch AGG-A of each feeder and on daytime failures. The predicted risk of the criterion reproduces both the components and the hours (Kendall's $\tau=0.80$) and places only 4\% of its risk on the 14 components that carry no realized risk, whereas the two-sided proxy places 41\% there ($\tau=0.02$). Across all eight groups (four data sets and two fallback modes, Fig.~\ref{fig:ranking}(d)--(f)), the criterion finds every component with realized risk (recall 1.00), and its $\tau$ is 0.65--0.81 against $-0.12$ to 0.47 for the proxies. Because many components carry zero risk, a predictor that knows the risky set and orders it at random already scores 0.54--0.93 (black bars). Within the risky set, the criterion reaches $\tau$ of 0.43--1.00 against $-0.11$ to 0.33 for the proxies. It also identifies the top-ranked component in six of the eight groups, whereas the proxies identify it in none. When the uncertain failure rates and repair times are drawn per component type from literature ranges~\cite{itu_gsup51,scheer2002,zhou2023,liu2022csee} (500 draws), the $\tau$ of the criterion exceeds that of both proxies in every draw of every group.

\emph{Day-ahead identification.} For the day-ahead question of which component is critical on which day, the signed day score of the criterion reaches an area under the curve (AUC) of 0.989 on System~M and 0.802 on System~T, against 0.981 and 0.773 for the two-sided proxy (difference not significant). When the violations of the judge with coordinated tap control serve as labels on System~T, so that violations reflect recoverability rather than the rule-based tap control, the signed day score is better (AUC 0.974 against 0.880, difference [0.058,~0.123]).

\emph{Comparison with a whole-day index.} Re-implemented on System~M with the nominal parameters, the whole-day index~\cite{lu2023} ranks AGG-A first (47.6\% of the risk, against 42.1\% for TTU-16/17/18). In contrast, the realized risk under HL ranks TTU-16/17/18 first (47.5--89.7\%) under all four metrics of Fig.~\ref{fig:ranking}(g), namely severity times duration and probability of a violation before repair, each with a fixed and an exponential repair time. Violations take hours to develop, and AGG-A is repaired in 2~h whereas the field unit takes 6~h. Varying the parameters (Fig.~\ref{fig:ranking}(g), right) shows that the two rankings differ when component types have similar failure rates and repair times that differ by a multiple.

\section{Independent Low-Voltage Feeder and Short Outages}
\label{app:feeder}
\emph{Bound and identification on System~I.} The irradiance of System~I is measured at one site, so its PV units are fully correlated, and one unit holds 74.8\% of the PV capacity. Three components carry risk in the stress scenario, all on the control paths of this dominant PV unit. No judge run outlives the OTT across all 16\,632 runs in the native and stress scenarios, and the judge attains the OTT on all 201 (RTF) and 234 (HL) critical events with $1\le\ott<H$. For day-ahead identification in the stress scenario, the signed day score of Appendix~\ref{app:ranking} beats the two-sided proxy under HL (AUC 0.998 against 0.988) and equals it under RTF. Because the three risky components share one PV unit, System~I tests the bound~\eqref{eq:bound}, not the ranking.

\emph{Short outages at 1-min resolution.} Hold-last is often justified by short interruptions, which 15-min steps cannot resolve. On System~I with the measured 1-min irradiance (stress scenario, 9~days, three components, six failure hours, 162 events per duration), plain hold-last outages of 1, 2, 5, 10, 15, 30, and 60~min turn 0, 2, 5, 10, 10, 10, and 26 events critical. Holding the last command bridges a few minutes in most but not all events, whereas holding it for an hour is unsafe.

\bibliographystyle{IEEEtran}
\bibliography{refs,refs_extra}

\end{document}